\documentclass[a4paper,fleqn]{cas-sc}

\usepackage[numbers,sort&compress]{natbib}
\usepackage{bm}
\usepackage{tikz}
\usetikzlibrary{arrows.meta,positioning,calc}
\usepackage[ruled,linesnumbered,noend]{algorithm2e}

\newcommand{\jj}{\mathrm{j}}
\newcommand{\E}{\mathbf{E}}
\newcommand{\B}{\mathbf{B}}
\newcommand{\D}{\mathbf{D}}
\newcommand{\Hf}{\mathbf{H}}
\newcommand{\J}{\mathbf{J}}
\newcommand{\nv}{\hat{\mathbf{n}}}
\newcommand{\Lam}{\boldsymbol{\Lambda}}
\newcommand{\lam}{\boldsymbol{\lambda}}
\newcommand{\vb}[1]{\bar{#1}}
\newcommand{\mb}[1]{\bar{\bar{#1}}}
\newcommand{\ip}[3]{\left\langle #1,\, #2\right\rangle_{#3}}
\newcommand{\curl}{\nabla\times}

\newcommand{\Wone}{W^{1}}
\newcommand{\Wtwo}{W^{2}}
\newcommand{\fetifour}{FETI-DP-4$\lambda$\xspace}
\newcommand{\fetitwo}{FETI-DP-2$\lambda$\xspace}
\newcommand{\fetione}{FETI-DP-1$\lambda$\xspace}
\newcommand{\Ffour}{\mb{F}_{4\lambda}}
\newcommand{\dfour}{\vb{d}_{4\lambda}}
\newcommand{\Rn}{\mathbb{R}}

\newproof{proof}{Proof}

\begin{document}
\let\WriteBookmarks\relax
\def\floatpagepagefraction{1}
\def\textpagefraction{.001}

\shortauthors{F. \c{S}\i k et al.}

\title[mode=title]{Two-Channel Transmission Conditions for Fast and Robust Domain Decomposition in Finite-Element Maxwell Solvers}
\shorttitle{Two-channel domain decomposition for mixed finite-element Maxwell solvers}

\author[1]{Furkan \c{S}\i k}[orcid=0009-0003-3001-7276]
\cormark[1]
\credit{Conceptualization, Methodology, Software, Validation, Formal analysis,
Investigation, Data curation, Visualization, Writing - original draft}
\affiliation[1]{organization={Department of Electrical and Computer Engineering
                 and ElectroScience Laboratory, The Ohio State University},
            city={Columbus},
            state={OH 43210},
            country={USA}}

\author[1]{Fernando L. Teixeira}
\credit{Conceptualization, Methodology, Resources, Supervision,
Funding acquisition, Writing - review \& editing}

\author[1]{Balasubramaniam Shanker}
\credit{Conceptualization, Methodology, Resources, Supervision,
Funding acquisition, Writing - review \& editing}

\cortext[1]{Corresponding author}

\begin{abstract}
A new dual-primal finite element tearing and interconnecting (FETI-DP) domain decomposition method (DDM) exhibiting unprecedented convergence rates is introduced for the solution of large-scale electromagnetic problems. The proposed DDM transmission condition (TC) enforces tangential-field and normal-flux continuity simultaneously across subdomain interfaces. Two channels are constructed from Faraday and Amp\`ere-Maxwell equations discretized based on a mixed $\mathbf{E}$-$\mathbf{B}$ finite-element setting with Whitney edge and face elements. The two-sided enforcement of the transmission conditions yields four Lagrange multipliers per interface, retains the dual-primal corner treatment, and requires no auxiliary surface currents or charges. Evanescent interface modes, which are problematic for the conventional TCs, are strongly suppressed by the proposed TC. The convergence of the global interface equation improves accordingly, most markedly on large multiscale problems where the conventional TCs converge slowly or stagnate. In addition, a double-sweep preconditioner acting on the interface blocks complements the proposed TC. Several numerical experiments, with different domain partitioning strategies, subdomain counts, and geometries, demonstrate rapid convergence, robustness with respect to the number of subdomains. Improved field continuity is also observed on DDM interfaces.
\end{abstract}


\maketitle

\section{Introduction}\label{sec:intro}

The finite element method (FEM) is among the most widely used numerical techniques for solving electromagnetic boundary value problems in complex geometries and media~\cite{jin2015,peterson1998,monk2003}. FEM offers high geometric flexibility with unstructured meshes that conform to arbitrarily shaped structures; material generality, with inhomogeneous, anisotropic, and lossy media properties incorporated at the element level; consistent field discretization with Whitney elements that automatically enforce the appropriate (tangential or normal) continuity conditions on the various vector fields and avoid spurious solutions; flexible treatment of conducting, impedance, and absorbing boundary conditions; and local adaptive mesh refinement capabilities. 

However, for large- and multiscale problems, FEM produces sparse linear systems with millions to billions of unknowns, straining both direct and iterative solvers. The application of domain decomposition methods (DDMs) to FEM makes such problems more tractable by adopting a divide-and-conquer strategy \cite{toselli2005} where the computational domain is first partitioned into subdomains, the field in each subdomain is computed separately, and the subdomain solutions are made consistent by selectively exchanging data across the interfaces between neighboring subdomains. The subdomain problems can be solved in parallel and chosen sufficiently small so that sparse direct solvers can be applied independently to each. The coupling between the subdomains represents the global computation step in DDM. When solving for the global coupling problem, iterative solvers can be employed whose cost per iteration is set by the (independent) subdomain solves. 

In general, DDMs can be classified into overlapping and non-overlapping.  Overlapping methods exchange data across an overlap region, whereas nonoverlapping methods couple neighboring subdomains only through their common interface, which keeps the communication costs minimal. Because of this, non-overlapping methods have become the standard choice in computational electromagnetics~\cite{lee2005,li2007,peng2012}. Within the nonoverlapping class, the coupling can be classified into Schwarz form, where the subdomain problems are solved concurrently with transmission conditions (TCs) exchanged across interfaces~\cite{dolean2009,lee2005,vouvakis2006,peng2012}, or substructured form, where the problem is first reduced to unknowns on the interfaces that can represent either the interface fields themselves, as in primal substructuring methods, or Lagrange multipliers that enforce the proper interface continuity conditions, as in the dual finite element tearing and interconnecting (FETI) family~\cite{farhat1991,farhat2001,toselli2005}.

The present work builds on FETI-DP, the dual-primal member of the FETI family \cite{farhat2001,klawonn2002,farhat2005}, which has arguably become one of the most widely used DDMs for large-scale electromagnetic analysis~\cite{li2006,li2007,roux2009,paraschos2012,xue2014,lu2023,lu2024}. Its appeal rests on three properties. First, each subdomain problem is factorized once by a sparse direct solver, and every subsequent iteration reuses the factors by means of independent, fully parallel subdomain solves. Second, corner edges shared by more than two subdomains are kept as primal unknowns and carry no dual multipliers (which eliminates the redundancy that pairwise interface multipliers otherwise introduce on these edges), while the continuity of the remaining interface unknowns is enforced through Lagrange multipliers. Assembled globally, the primal unknowns form a small coarse problem that propagates information across all subdomains in every iteration, the mechanism behind the numerical scalability of FETI-DP. Third, with the subdomain interiors eliminated, the three-dimensional volumetric problem reduces to a two-dimensional global interface equation whose unknowns are multipliers and whose action consists of subdomain-level solves and one coarse solve, so that the iteration runs on a small fraction of the original unknowns. This global interface equation can be solved iteratively by a Krylov subspace method. The convergence of this iterative solver governs the computational efficiency, robustness, and scalability of the entire DDM framework.

The transmission condition (TC) imposed on the subdomain interfaces determines the spectrum of the interface operator and hence the convergence of the Krylov iteration. The first dual-primal formulation developed for Maxwell's equations, \fetione \cite{li2006}, enforced tangential continuity of the electric field through a single Lagrange multiplier per interface, which represents the tangential magnetic trace and enters each subdomain problem as Neumann data. The subdomain problems are then closed cavities with magnetic walls. These equivalent cavities become resonant once the subdomains exceed half a wavelength and the iterative solver slows down with increasing frequency~\cite{li2006,li2007}. This shortcoming was overcome by the Robin (or first-order) TC introduced by Despr\'es \cite{despres1991,despres1992} and developed further for Maxwell's equations in \cite{stupfel2000,lee2005,vouvakis2006,li2007,zhao2007,paraschos2012}. The Robin TC combines the tangential magnetic and electric traces, $\nv\times\Hf$ and $\nv\times(\nv\times\E)$, through a complex impedance. Imposed on both sides of every interface, the Robin TC is incorporated by two Lagrange multipliers per interface (one per side), which defines \fetitwo \cite{li2007}. The Robin TC removes the resonances and it has become a very popular nonoverlapping DDMs for Maxwell's equations~\cite{li2007,dolean2009,rawat2010,peng2012,zhao2007}. However, the Robin TC is not without drawbacks. From a Fourier analysis~\cite{lee2005,peng2010one,dolean2009}, it is easy to determine that the Robin TC is transparent to normally incident propagating mode and damps the remaining propagating modes. However, its per-mode convergence factor equals one for evanescent modes, which are therefore left undamped during the iterative solve. Convergence therefore slows down or stagnates wherever the interfaces carry strong evanescent coupling, as they do with thin subdomains, fine geometric details, or closely spaced interfaces.

Second-order TCs (SOTCs) augment the Robin TC with surface differential operators acting on the tangential traces, whose coefficients are tuned to place zeros of the convergence factor in the evanescent range. The SOTC-TE condition adds a surface curl-curl term for the transverse electric (TE) evanescent modes \cite{peng2010one}, and the SOTC-Full condition adds a surface grad-div term for the transverse magnetic (TM) evanescent modes as well \cite{rawat2010,peng2010nonconformal,xue2014,dolean2009,dolean2015,elbouajaji2015}. These conditions extend the damping into the evanescent range, but only over the band of modes for which they are tuned. The coefficients are fitted to a single maximum transverse wavenumber, set by a representative mesh size and the polynomial order. SOTC-TE leaves the TM evanescent family undamped altogether, and for both conditions the convergence factor reverts toward the Robin TC value beyond the tuned zeros. The deep-evanescent range carries the fine-scale field components excited at corner edges, ports, and material and geometric discontinuities, and on multiscale meshes, whose element sizes span orders of magnitude, it extends far beyond any single tuned wavenumber. There, the SOTCs behave much like the Robin TC, so that large multiscale problems, which couple through precisely these modes, still converge slowly or stagnate. The SOTCs thus alleviate the evanescent-mode problem without resolving it.

The improvement offered by the SOTCs also has a computational cost. The implementation introduces auxiliary surface currents and charges on every interface, which enlarge the interface system, are redundant on corner edges, and make the DDM matrix nearly singular unless dedicated corner penalties or constraints are added \cite{peng2010nonconformal,lu2023,lu2024}. Finally, even with the SOTCs, the continuity of the normal fluxes across the interfaces is not enforced directly, since all of these conditions act on a single impedance relation between the tangential traces, so that the interface flux jumps remain at the level of the Robin TC. As a result, none of these TCs guarantees robust convergence on large-scale electromagnetic problems, and practitioners have increasingly turned to direct-solver-based DDMs, which avoid convergence stagnation altogether \cite{moshfegh2016,moshfegh2019,makris2022,lu2024direct} but give up the inherent advantages of iterative DDMs, namely computational scalability, massive parallelism, and efficiency in both solution time and memory. The open problem, therefore, is to find a TC under which the global interface equation remains inexpensive to solve iteratively and the iteration converges rapidly and robustly across diverse problem settings.

This paper presents a new TC with unprecedented convergence rate that departs from the single-relation structure of the Robin TC and the SOTCs, both developed for the vector wave equation. It is built upon a mixed $\E$-$\B$ finite-element discretization of the coupled first-order Maxwell curl equations \cite{he2007mixed,he2007differential}, in which the electric field is expanded in Whitney edge elements and the magnetic flux density in Whitney face elements, so that normal fluxes as well as tangential traces can enter the interface exchange. The Faraday and Amp\`ere-Maxwell equations each contribute one transmission channel that pairs a tangential field with its own normal flux. The two-sided enforcement of both channels within the dual-primal framework defines the \fetifour method \cite{sik2026awpl}. Giving each curl equation its own channel removes the single-coefficient limitation of the Robin TC. Section~\ref{sec:tc-analysis} shows that the evanescent modes are damped monotonically. This is especially beneficial in the deep-evanescent spectrum where the Robin TC stagnates and the SOTCs rebound. A double-sweep preconditioner complements its local damping with the global propagation of the interface residual. The proposed transmission condition makes iterative FETI-DP reliably applicable to large multiscale electromagnetic problems of practical interest without giving up scalability and computational efficiency that distinguish DDMs.

The key contributions of this paper can be itemized as follows.
\begin{enumerate}
\item A two-channel TC is constructed from the first-order Faraday and Amp\`ere-Maxwell equations in the mixed $\E$-$\B$ finite-element setting with Whitney edge and face elements. Each channel pairs a tangential field with its own normal flux, so that tangential-field and normal-flux continuity are imposed simultaneously and directly on the subdomain interfaces, without auxiliary interface unknowns and without corner constraints beyond the primal corner edges.

\item The two-channel TC is analyzed with the half-space Fourier analysis of \cite{lee2005,dolean2009}, with which the convergence of the Robin TC was analyzed and the SOTCs were designed \cite{peng2010one,rawat2010,peng2010nonconformal}, so that all three conditions are compared on the same footing. The per-mode convergence factor is obtained in closed form. It shows that the two-channel TC damps both the TE and the TM evanescent families, each through its own channel, and that the factor decreases monotonically away from cutoff, falling off with the fourth power of the transverse wavenumber in the evanescent range. The Robin TC, in contrast, leaves all evanescent modes undamped, and the damping of the SOTCs fades back toward this undamped Robin behavior beyond their tuned zeros. Deep in the evanescent range the two-channel TC thus damps the interface modes by orders of magnitude more strongly than the conventional TCs, and the evanescent-mode stagnation that limits them is removed.

\item The two-sided enforcement of the two channels, with four Lagrange multipliers per interface and the primal corner edges of the dual-primal framework, defines the \fetifour method. The corner edges are handled by the coarse problem alone, so that the redundancy and the corner penalties do not arise, and the global interface equation retains the FETI-DP structure, with an action that consists of subdomain solves and one coarse solve. The resulting interface iteration converges rapidly and is robust with respect to the number of subdomains and subdomain volumes, the partitioning strategy, and the geometry.

\item Because tangential-field and normal-flux continuity are both enforced, the solution obtained at a given solver tolerance exhibits interface field and flux jumps that are orders of magnitude smaller than with the Robin TC and the SOTCs. The restored continuity also improves the accuracy of the DDM solution, most markedly at relaxed solver tolerances.

\item Double-sweep preconditioning, originally developed for optimized Schwarz methods \cite{stolk2013,vion2014,gander2019}, is applied here to the FETI-DP interface equation in the form of an inexpensive block Gauss-Seidel preconditioner built from interface blocks of the interface operator formed in the setup. Its forward and backward sweeps propagate the interface residual across the whole decomposition and complement the local damping of the two-channel TC. Combined with the two-channel TC, the preconditioner reduces the iteration count by up to a further order of magnitude (for a total reduction of up to two orders of magnitude relative to the Robin TC and the SOTCs) and keeps the iteration count nearly insensitive to the number of subdomains.

\item The proposed method is validated on a sequence of challenging three-dimensional problems, most of them including strong evanescent interface couplings where the conventional TCs converge slowly or stagnate. The problems considered comprise waveguide discontinuities, an X-band bandpass filter, multilayer printed circuit boards, a photonic bandgap structure, and a Vivaldi antenna array with radome. These problems involve uniform, irregular, and graph-based partitionings, subdomain counts from a few to several hundred, and a range of port, material, and geometric configurations of practical complexity. Across these problems, the two-channel TC converges rapidly and robustly, with iteration counts that remain consistently very low and largely insensitive to the number of subdomains while  preserving accuracy. Problems on which the conventional TCs stall are thereby brought within reach of iterative FETI-DP.
\end{enumerate}

The remainder of this paper is organized as follows. Section~\ref{sec:theory} develops the theory, from the mixed $\E$-$\B$ formulation and the two-channel TC to the half-space analysis, the \fetifour interface system, the preconditioner, and the computational cost. Section~\ref{sec:results} reports the numerical experiments, and Section~\ref{sec:conclusions} provides some concluding remarks.

\section{Theory}\label{sec:theory}

This section develops the proposed method. Section~\ref{sec:formulation} presents the mixed $\E$-$\B$ finite-element formulation, and Section~\ref{sec:weak} the nonoverlapping partition and the local subdomain problems. Section~\ref{sec:tc-derivation} introduces the two-channel TC, Section~\ref{sec:tc-analysis} analyzes its convergence on the half-space model, and Section~\ref{sec:tc-system} assembles the \fetifour interface system. Section~\ref{sec:precond} constructs the double-sweep interface preconditioner, and Section~\ref{sec:cost} analyzes the computational complexity of the proposed algorithm.

\subsection{Mixed $\E$-$\B$ finite-element formulation}\label{sec:formulation}

Let $\Omega\subset\Rn^{3}$ be a bounded domain filled with a linear, isotropic and piecewise homogeneous medium of permittivity $\varepsilon$ and permeability $\mu$. With the time convention $e^{\jj\omega t}$, where $\omega$ is the angular frequency and $\jj=\sqrt{-1}$, the electric field intensity $\E$, the magnetic field intensity $\Hf$, the electric flux density $\D$ and the magnetic flux density $\B$ satisfy the Faraday and Amp\`ere-Maxwell equations
\begin{align}
\curl\E &= -\jj\omega\B, \label{eq:faraday}\\
\curl\Hf &= \J+\jj\omega\D, \label{eq:ampere}
\end{align}
where $\J$ is the impressed current density and the constitutive relations are $\D=\varepsilon\E$ and $\Hf=\mu^{-1}\B$. The boundary is divided into parts, $\partial\Omega=\bigcup_{\ell}\Sigma_{\ell}$, on which the fields satisfy boundary conditions of the form
\begin{equation}
\mathcal{B}_{\ell}(\E,\Hf)=\mathbf{g}_{\ell}\quad\text{on }\Sigma_{\ell},
\label{eq:bc}
\end{equation} 
with a boundary operator $\mathcal{B}_{\ell}$ and data $\mathbf{g}_{\ell}$ specified on $\Sigma_{\ell}$. Perfectly conducting walls, impedance and absorbing boundaries, ports and other standard conditions all take this generic form \cite{jin2015}.

\begin{figure}[pos=t]
\centering
\includegraphics[width=0.7\linewidth]{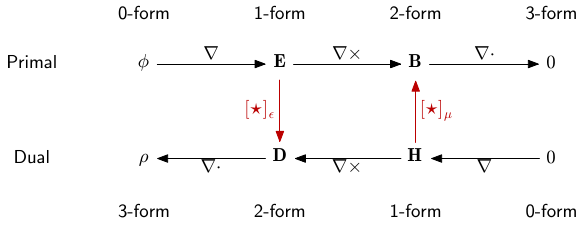}
\caption{Primal and dual discrete \emph{de-Rham} complexes, linked by the Hodge operators
$[\star]_{\varepsilon}$ and $[\star]_{\mu}$ of the constitutive relations~\cite{lattice2014}.}
\label{fig:derham}
\end{figure}

Instead of eliminating $\B$ to obtain the second-order vector wave equation, both curl equations are discretized on a tetrahedral mesh with mixed basis functions (Whitney forms)
~\cite{bossavit1988,bossavit1998,hiptmair2002,he2007mixed,he2007differential,crawford2020}. The electric field intensity (1-form) is expanded in the edge functions $\mathbf{W}^{(1)}_{a}$ and the magnetic flux density (2-form) in the face functions $\mathbf{W}^{(2)}_{f}$~\cite{lattice2014} as
\begin{equation}
\E=\sum_{a}e_{a}\,\mathbf{W}^{(1)}_{a}\in\Wone\subset H(\mathrm{curl};\Omega),\qquad
\B=\sum_{f}b_{f}\,\mathbf{W}^{(2)}_{f}\in\Wtwo\subset H(\mathrm{div};\Omega),
\label{eq:expansion}
\end{equation}
where $a$ runs over the mesh edges and $f$ over the mesh faces, and $e_{a}$ and $b_{f}$ are the circulations of $\E$ along the edges and the fluxes of $\B$ through the faces, respectively. On a face $f$ of area $|f|$ and unit normal $\nv$ only $\mathbf{W}^{(2)}_{f}$ has a nonzero normal trace, so that $\nv\cdot\B=b_{f}/|f|$. The two spaces belong to the discrete \emph{de-Rham} complex (Fig.~\ref{fig:derham}) \cite{he2007mixed,crawford2024}.

\subsection{Nonoverlapping partition and local problems}\label{sec:weak}

Let $\Omega=\bigcup_{i=1}^{N_{s}}\Omega^{i}$ be a nonoverlapping partition of the mesh into $N_{s}$ subdomains, with interfaces $\Gamma^{ij}=\partial\Omega^{i}\cap\partial\Omega^{j}$, neighbor sets $\mathcal{N}^{i}=\{j\neq i:|\Gamma^{ij}|>0\}$, local interfaces $\Gamma^{i}=\bigcup_{j\in\mathcal{N}^{i}}\Gamma^{ij}$ and outward unit normals $\nv^{i}$, so that $\nv^{i}=-\nv^{j}$ on $\Gamma^{ij}$. The subdomain triangulations are conformal on the interfaces; nonconformal interfaces \cite{xue2012nonconformal,xue2014hybrid} are not considered here. Every mesh face on the interfaces belongs to exactly two subdomains, and the edges that belong to more than two subdomains form the corner edge set $\mathcal{E}_{c}$. Boldface denotes vector fields, an overbar a vector of discrete coefficients and a double overbar a matrix; the superscripts $i$ and $(i)$ index the subdomain in continuous and discrete quantities, the superscript $S$ marks a Schur-reduced quantity, $\varepsilon_{i}$ and $\mu_{i}$ are the material parameters in $\Omega^{i}$, constant on each element, and $\ip{\mathbf{u}}{\mathbf{v}}{X}=\int_{X}\mathbf{u}\cdot\mathbf{v}\,dX$.
In $\Omega^{i}$ the $N^{(i)}_{e}$ edge and $N^{(i)}_{f}$ face coefficients are collected in $\vb{e}^{(i)}$ and $\vb{b}^{(i)}$, and the mixed unknown is ordered as $\vb{x}^{(i)}=(\vb{b}^{(i),T},\vb{e}^{(i),T})^{T}$. Testing \eqref{eq:faraday} against $\mu_{i}^{-1}\mathbf{W}^{(2)}_{f}$ and \eqref{eq:ampere} against $\mathbf{W}^{(1)}_{a}$, and separating the interface traces from the volume terms, gives the face and edge rows
\begin{align}
\jj\omega\,\mb{M}^{(i)}_{B}\vb{b}^{(i)}+\mb{C}^{(i),\mathrm{a}}\vb{e}^{(i)}
+\ip{\mu_{i}^{-1}\mathbf{W}^{(2)}_{f}}{\nv^{i}\times\E^{i}}{\Gamma^{i}} &= 0,\label{eq:face-rows}\\
-\big(\mb{C}^{(i)}\big)^{T}\vb{b}^{(i)}+\big(\jj\omega\,\mb{M}^{(i)}_{E}+\mb{Y}^{(i)}\big)\vb{e}^{(i)}
-\ip{\mathbf{W}^{(1)}_{a}}{\nv^{i}\times\Hf^{i}}{\Gamma^{i}} &= \vb{f}^{(i)}_{E},\label{eq:edge-rows}
\end{align}
with the face and edge mass matrices $[\mb{M}^{(i)}_{B}]_{ff'}=\ip{\mu_{i}^{-1}\mathbf{W}^{(2)}_{f}}{\mathbf{W}^{(2)}_{f'}}{\Omega^{i}}$ and $[\mb{M}^{(i)}_{E}]_{aa'}=\ip{\varepsilon_{i}\mathbf{W}^{(1)}_{a}}{\mathbf{W}^{(1)}_{a'}}{\Omega^{i}}$, the discrete curl coupling $[\mb{C}^{(i)}]_{fa}=\ip{\mu_{i}^{-1}\mathbf{W}^{(2)}_{f}}{\curl\mathbf{W}^{(1)}_{a}}{\Omega^{i}}$, its adjoint block $\mb{C}^{(i),\mathrm{a}}$, which differs from $\mb{C}^{(i)}$ by the interface trace of $\nv^{i}\times\mathbf{W}^{(1)}_{a}$, the admittance matrix $\mb{Y}^{(i)}$ of the absorbing and port conditions \eqref{eq:bc} on the exterior boundary, and the tested impressed current and port data $\vb{f}^{(i)}_{E}$. The two interface pairings
\begin{equation}
\ip{\mu_{i}^{-1}\mathbf{W}^{(2)}_{f}}{\nv^{i}\times\E^{i}}{\Gamma^{i}},\qquad
-\ip{\mathbf{W}^{(1)}_{a}}{\nv^{i}\times\Hf^{i}}{\Gamma^{i}},
\label{eq:pairings}
\end{equation}
in the face and edge rows are the only places where the subdomain problem is open to its neighbors, and a DDM is specified by the data supplied to them, that is, by the TC.

The conventional TCs were formulated for the vector wave equation, in which $\E$ is the only unknown and only the edge pairing in \eqref{eq:pairings} appears. In \fetione \cite{li2006} the tangential magnetic trace enters as Neumann data through one multiplier per interface. The Robin TC \cite{despres1991,lee2005,li2007} exchanges, from each side, the combination
\begin{equation}
\nv^{i}\times\curl\E^{i}+\alpha\,\nv^{i}\times(\nv^{i}\times\E^{i}),
\label{eq:robin-e}
\end{equation}
with a complex Robin coefficient $\alpha$, commonly $\alpha=\jj k$ with the wavenumber $k$ \cite{lee2005,paraschos2012}. Two multipliers per interface, one per side, carry the exchange in \fetitwo. In the mixed $\E$-$\B$ setting the Robin TC has been used in the admittance form \cite{crawford2024}
\begin{equation}
\Lam_{R}^{ij}=\nv^{i}\times\Hf^{i}-Y_{R}\,\nv^{i}\times(\nv^{i}\times\E^{i})
\label{eq:robin}
\end{equation}
which, since $\nv\times\curl\E=-\jj\omega\mu\,\nv\times\Hf$, equals \eqref{eq:robin-e} divided by $-\jj\omega\mu$ for the Robin admittance $Y_{R}=\alpha/(\jj\omega\mu)$, that is, $Y_{R}=k/(\omega\mu)$ for $\alpha=\jj k$. The SOTCs add second-order tangential differential operators to \eqref{eq:robin-e}, a surface curl-curl term for the TE evanescent modes in SOTC-TE \cite{peng2010one} and an additional surface grad-div term for the TM modes in SOTC-Full \cite{rawat2010,peng2010nonconformal}. Their coefficients are tuned to a maximum transverse wavenumber set by the mesh, and their realization introduces auxiliary surface currents and charges on the interfaces, which require dedicated corner treatments \cite{peng2010nonconformal,lu2023,lu2024}. All of these conventional conditions transmit one vector relation between the tangential traces. None of them enforces the normal fluxes directly.

\subsection{Two-channel transmission condition}\label{sec:tc-derivation}

This subsection introduces the two-channel TC developed in this work and formulates it in the mixed $\E$-$\B$ setting of Sections~\ref{sec:formulation} and~\ref{sec:weak}. It derives one transmission channel from each of the Faraday and Amp\`ere-Maxwell equations, closes the local problems with the two channels, and establishes the interface exchange between the subdomains together with the continuity that it enforces. The Fourier analysis of the proposed TC on the half-space model is given in Section~\ref{sec:tc-analysis}, and the GMRES convergence of the global interface equation of the resulting method is demonstrated in Section~\ref{sec:results}.

Each pairing in \eqref{eq:pairings} originates in one curl equation, and each curl equation also fixes one normal flux on the interface. The two-channel TC uses this structure. It associates with the Faraday equation the channel trace
\begin{equation}
\Lam_{1}^{ij}=\nv^{i}\times\E^{i}+a_{B,i}\,\nv^{i}\big(\nv^{i}\cdot\B^{i}\big),
\label{eq:tc1}
\end{equation}
and with the Amp\`ere-Maxwell equation the channel trace
\begin{equation}
\Lam_{2}^{ij}=\nv^{i}\times\Hf^{i}+a_{D,i}\,\nv^{i}\big(\nv^{i}\cdot\D^{i}\big),
\label{eq:tc2}
\end{equation}
both built on $\Gamma^{ij}$ from the fields of $\Omega^{i}$. The tangential part of each channel is the trace required by the corresponding pairing in \eqref{eq:pairings}, and the normal part is the flux of the same equation. The tangential traces carry unit weight, and the flux coefficients $a_{B,i}$ and $a_{D,i}$ carry a wave speed $v_{i}$, which renders the two parts of each channel commensurate, since in a traveling wave $\B$ and $\D$ are the tangential fields divided by a velocity. On each side the channel traces are tied to two Lagrange multipliers $\lam_{1}^{ij}$ and $\lam_{2}^{ij}$, which are the incoming interface data of $\Omega^{i}$,
\begin{equation}
\Lam_{q}^{ij}+\lam_{q}^{ij}=\mathbf{0}\quad\text{on }\Gamma^{ij},\qquad q=1,2,
\label{eq:multiplier}
\end{equation}
so that every interface carries four multipliers, two channels on each of its two sides.

Solving \eqref{eq:multiplier} for the tangential traces,
\begin{align}
\nv^{i}\times\E^{i}&=-\lam_{1}^{ij}-a_{B,i}\,\nv^{i}\big(\nv^{i}\cdot\B^{i}\big), \label{eq:tc1-solved}\\
\nv^{i}\times\Hf^{i}&=-\lam_{2}^{ij}-a_{D,i}\,\nv^{i}\big(\nv^{i}\cdot\D^{i}\big), \label{eq:tc2-solved}
\end{align}
and substituting them into \eqref{eq:pairings}, summed over $j\in\mathcal{N}^{i}$, closes the local problem,
\begin{equation}
\mb{A}^{(i)}\vb{x}^{(i)}+\mb{G}^{(i)}\vb{\lambda}^{(i)}=\vb{f}^{(i)},
\label{eq:local}
\end{equation}
\begin{equation}
\mb{A}^{(i)}=
\begin{bmatrix}
\jj\omega\,\mb{M}^{(i)}_{B}-a_{B,i}\,\mb{N}^{(i)}_{B} & \mb{C}^{(i),\mathrm{a}}\\[2pt]
-\big(\mb{C}^{(i)}\big)^{T} & \jj\omega\,\mb{M}^{(i)}_{E}+a_{D,i}\,\mb{N}^{(i)}_{D}
\end{bmatrix},\qquad
\mb{G}^{(i)}=\operatorname*{blkdiag}_{j\in\mathcal{N}^{i}}\big(-\mb{Q}^{ij}_{1},\ \mb{Q}^{ij}_{2}\big),
\label{eq:local-blocks}
\end{equation}
where $\vb{\lambda}^{(i)}$ collects the multiplier coefficients of all interfaces of $\Omega^{i}$, ordered as $(\vb{\lambda}^{ij}_{1},\vb{\lambda}^{ij}_{2})$ for $j\in\mathcal{N}^{i}$, and $\vb{f}^{(i)}=(\vb{0}^{T},\vb{f}^{(i),T}_{E})^{T}$. The multiplier $\lam_{1}^{ij}$ is expanded in the interface traces of the face functions and $\lam_{2}^{ij}$ in those of the edge functions, so that the pairing blocks of the channel load $\mb{G}^{(i)}$ are the trace Gram matrices
\begin{equation}
[\mb{Q}^{ij}_{1}]_{ff'}=\ip{\mu_{i}^{-1}\mathbf{W}^{(2)}_{f}}{\mathbf{W}^{(2)}_{f'}}{\Gamma^{ij}},\qquad
[\mb{Q}^{ij}_{2}]_{aa'}=\ip{\mathbf{W}^{(1)}_{a}}{\mathbf{W}^{(1)}_{a'}}{\Gamma^{ij}}.
\label{eq:Q}
\end{equation}
The flux pairings assemble into two normal operators. The Faraday operator is the Gram matrix of the normal face traces,
\begin{equation}
[\mb{N}^{(i)}_{B}]_{ff'}=\ip{\mu_{i}^{-1}\,\nv^{i}\cdot\mathbf{W}^{(2)}_{f}}{\nv^{i}\cdot\mathbf{W}^{(2)}_{f'}}{\Gamma^{i}}
=\delta_{ff'}\,\frac{\mu_{i}^{-1}}{|f|},
\label{eq:NB}
\end{equation}
which is diagonal by the trace property of Section~\ref{sec:formulation}. Since the face coefficients are the fluxes of $\B$ through the faces, the Faraday channel imposes the normal magnetic flux directly on them, through the inner products of the Whitney face functions, whereas the Robin TC and the SOTCs act on the tangential traces only. Neither operator introduces an auxiliary unknown.

The two sides are interconnected by requiring that the multiplier of one side equal the channel trace of the other, evaluated with the normal of the receiving side,
\begin{equation}
\lam_{q}^{ij}+\Lam_{q}^{ij}\big[\E^{j},\B^{j}\big]=\mathbf{0}\quad\text{on }\Gamma^{ij},\qquad q=1,2,
\label{eq:interconnect}
\end{equation}
where $\Lam_{q}^{ij}[\E^{j},\B^{j}]$ denotes \eqref{eq:tc1} or \eqref{eq:tc2} evaluated with the fields of $\Omega^{j}$ and the normal $\nv^{i}$. Eliminating the neighbor's tangential trace with \eqref{eq:tc1-solved} and \eqref{eq:tc2-solved} written for $\Omega^{j}$, and using $\nv^{i}=-\nv^{j}$, leaves the exchange
\begin{equation}
\lam_{q}^{ij}+\lam_{q}^{ji}+\big(a_{q,i}+a_{q,j}\big)\,\nv^{j}\big(\nv^{j}\cdot\mathbf{U}_{q}^{j}\big)=\mathbf{0},
\qquad \mathbf{U}_{1}=\B,\ \mathbf{U}_{2}=\D,\ a_{1}=a_{B},\ a_{2}=a_{D},
\label{eq:exchange-cont}
\end{equation}
whose discrete form is
\begin{equation}
\vb{\lambda}_{q}^{ij}+\mb{P}^{ij}_{q}\big(\vb{\lambda}_{q}^{ji}+\mb{T}^{ji}_{q}\,\vb{x}^{(j)}\big)=\vb{0},\qquad q=1,2,
\label{eq:exchange}
\end{equation}
with $\mb{P}^{ij}_{q}$ the signed face or edge orientation matrix that expresses traces on $\Gamma^{ji}$ in the orientation of $\Gamma^{ij}$ and $\mb{T}^{ji}_{q}$ the flux pairing rows of \eqref{eq:exchange-cont} restricted to $\Gamma^{ji}$. Equation \eqref{eq:exchange} is the only coupling between the subdomains; it updates the multipliers of one side from those of the other side and from the neighbor's normal flux. The face exchange is written with the same orientation and scaling on both sides, so that the flux received by $\Omega^{i}$ is exactly the flux sent by $\Omega^{j}$.

At convergence, \eqref{eq:multiplier} and \eqref{eq:interconnect} give $\Lam_{q}^{ij}[\E^{i},\B^{i}]=\Lam_{q}^{ij}[\E^{j},\B^{j}]$ on every interface. The flux enters the exchange \eqref{eq:exchange} through the sum of the coefficients of the two sides. The channel conditions therefore make the tangential electric and magnetic fields and the normal magnetic and electric flux densities continuous across the interfaces in the same sense as across the mesh faces inside each subdomain, and the converged DDM solution coincides with the finite-element solution on the whole domain $\Omega$. The conventional TCs exchange tangential data only and do not impose the normal fluxes during the iteration. The two-channel TC imposes the tangential field intensities and the normal flux densities directly on the interfaces, as part of the data that every subdomain receives in every iteration.

\subsection{Half-space Fourier analysis}\label{sec:tc-analysis}

The convergence of a TC is commonly analyzed via a model problem in which the Fourier modes of the interface error decouple. In two homogeneous half-spaces separated by a planar interface, each mode passes back and forth between the subdomains independently of the others, and the TC fixes its convergence factor in closed form. This model leaves out the discretization, the finite size of the subdomains, their corner edges and material contrasts, so its factors do not fully predict the iteration counts of a discrete method. It provides, however, direct insight into the mechanism by which a TC damps or fails to damp each interface mode, which has made the model the significant tool for analyzing and designing TCs \cite{dolean2015ddm}. It explains the convergence of the Robin-type conditions of Lions \cite{lions1990} and Despr\'es \cite{despres1991,despres1992}. The improved TCs of the optimized Schwarz methods \cite{gander2006} for the Helmholtz and Maxwell equations \cite{collino2000,gander2002,alonso2006,dolean2009,elbouajaji2012,gander2019} and the quasi-optimal TCs \cite{boubendir2012,elbouajaji2015} were derived from it. In computational electromagnetics, the model was used to show that the Robin TC leaves the evanescent interface modes undamped \cite{lee2005}, and the SOTCs were designed in the same model to damp them \cite{peng2010one,rawat2010,peng2010nonconformal,dolean2015} and applied to large-scale problems \cite{peng2012,peng2013proc}. The two-channel TC was designed along the same route. The analysis below isolates the modal mechanism by which the Robin TC and the SOTCs lose effectiveness in the evanescent regime and shows how the proposed two-channel TC overcomes this limitation, while Section~\ref{sec:results} demonstrates the convergence of the resulting \fetifour algorithm on fully discretized three-dimensional electromagnetic problems.

Following \cite{lee2005,peng2010one,dolean2009}, the two half-spaces are $\Omega_{1}=\{z<0\}$ and $\Omega_{2}=\{z>0\}$, separated by the interface $\Gamma=\{z=0\}$ and filled with a homogeneous medium with $k=\omega\sqrt{\mu\varepsilon}$, $\eta=\sqrt{\mu/\varepsilon}$ and $v=1/\sqrt{\mu\varepsilon}$. The error of the interface iteration satisfies the source-free Maxwell equations in each half-space and is outgoing from $\Gamma$. A two-dimensional Fourier transform along $\Gamma$ decomposes it into modes with transverse wave vector $\mathbf{k}_{\tau}$ and transverse wavenumber $\beta=|\mathbf{k}_{\tau}|$. In the rotated frame $(\hat{\mathbf{u}},\hat{\mathbf{v}},\hat{\mathbf{z}})$ with $\hat{\mathbf{v}}=\mathbf{k}_{\tau}/\beta$ and $\hat{\mathbf{u}}=\hat{\mathbf{v}}\times\hat{\mathbf{z}}$, each mode splits into a part that is transverse electric (TE) and a part that is transverse magnetic (TM) with respect to $\hat{\mathbf{z}}$ \cite{lee2005}, and the modal fields vary as $e^{-\jj\mathbf{k}_{\tau}\cdot\mathbf{r}}e^{\sigma z}$ with
\begin{equation}
s(\beta)=\sqrt{\beta^{2}-k^{2}}=
\begin{cases}\jj\kappa,\quad \kappa=\sqrt{k^{2}-\beta^{2}}, & \beta<k,\\[2pt]
\sqrt{\beta^{2}-k^{2}}>0, & \beta>k,\end{cases}
\label{eq:decay}
\end{equation}
where $\sigma=+s$ for a mode outgoing into $\Omega_{1}$ and $\sigma=-s$ for a mode outgoing into $\Omega_{2}$. Modes with $\beta<k$ propagate away from the interface and modes with $\beta>k$ decay away from it; the deep-evanescent modes with $\beta\gg k$ are the fine-scale components excited at corner edges, ports and geometric detail.
\paragraph{Interface traces of the outgoing modes:}
For a TE mode, $\E=E_{u}\hat{\mathbf{u}}$ and the Faraday equation gives
$\eta\Hf=E_{u}\,(\jj\sigma\hat{\mathbf{v}}-\beta\hat{\mathbf{z}})/k$. For a TM mode, $\Hf=H_{u}\hat{\mathbf{u}}$ and the Amp\`ere-Maxwell equation gives $\E=\eta H_{u}\,(-\jj\sigma\hat{\mathbf{v}}+\beta\hat{\mathbf{z}})/k$. With the wave-speed normalization $a_{B}=a_{D}=v$ of the flux coefficients (Section~\ref{sec:tc-derivation}) and the Amp\`ere channel multiplied by $\eta$, the two channel traces of a mode form the vector
\begin{equation}
\mathbf{w}=\big(E_{u},\ E_{v},\ vB_{z}\ \big|\ \eta H_{u},\ \eta H_{v},\ \eta vD_{z}\big)^{T},
\qquad vB_{z}=\eta H_{z},\qquad \eta vD_{z}=E_{z},
\label{eq:w}
\end{equation}
whose first three entries are the Faraday channel and the last three the Amp\`ere channel, all in units of the electric field; the tangential components differ from those of $\nv\times\E$ and $\nv\times\Hf$ by a rotation, which leaves all inner products unchanged. Table~\ref{tab:traces} lists $\mathbf{w}$ for the outgoing modes of the two sides, normalized by $E_{u}=-1$ for TE and $\eta H_{u}=-1$ for TM, and we write $\mathbf{w}(s)$ for the mode outgoing into $\Omega_{1}$ and $\mathbf{w}(-s)$ for the mode outgoing into $\Omega_{2}$. Between the two sides only the tangential magnetic field of the TE mode and the tangential electric field of the TM mode change sign; the other tangential component and the normal flux of each mode are the same on both sides.

\begin{table}[t]
\caption{Channel traces \eqref{eq:w} of the outgoing TE and TM modes on the interface
$\Gamma$ of the half-space model, normalized by $E_{u}=-1$ (TE) and $\eta H_{u}=-1$
(TM), with $s$ given by \eqref{eq:decay}.}
\label{tab:traces}
\begin{tabular*}{\tblwidth}{@{}LLCCCCCC@{}}
\toprule
 & & \multicolumn{3}{c}{Faraday channel} & \multicolumn{3}{c}{Amp\`ere channel}\\
Mode & Outgoing into & $E_{u}$ & $E_{v}$ & $\eta H_{z}$ & $\eta H_{u}$ & $\eta H_{v}$ & $E_{z}$\\
\midrule
TE & $\Omega_{1}$, $\mathbf{w}(s)$ & $-1$ & $0$ & $\beta/k$ & $0$ & $-\jj s/k$ & $0$\\
TE & $\Omega_{2}$, $\mathbf{w}(-s)$ & $-1$ & $0$ & $\beta/k$ & $0$ & $\jj s/k$ & $0$\\
TM & $\Omega_{1}$, $\mathbf{w}(s)$ & $0$ & $\jj s/k$ & $0$ & $-1$ & $0$ & $-\beta/k$\\
TM & $\Omega_{2}$, $\mathbf{w}(-s)$ & $0$ & $-\jj s/k$ & $0$ & $-1$ & $0$ & $-\beta/k$\\
\bottomrule
\end{tabular*}
\end{table}

\paragraph{Single-relation conditions:}
The Robin TC and the SOTCs transport one relation between the tangential traces and determine, per polarization, one modal amplitude from one scalar equation. Writing the condition with a Fourier symbol $\mathcal{S}(\beta)$ in place of the Robin coefficient $\alpha$ of \eqref{eq:robin-e}, the traces of Table~\ref{tab:traces} give the per-mode convergence factors \cite{lee2005,peng2010one}
\begin{equation}
\rho_{\mathrm{TE}}=\left|\frac{s-\mathcal{S}}{s+\mathcal{S}}\right|^{2},\qquad
\rho_{\mathrm{TM}}=\left|\frac{k^{2}+\mathcal{S}s}{k^{2}-\mathcal{S}s}\right|^{2},
\label{eq:rho-scalar}
\end{equation}
where $\rho$ is the magnitude of the ratio of the modal amplitudes of a subdomain after and before one full iteration, in which the data travel from $\Omega_{1}$ to $\Omega_{2}$ and back. The Robin choice $\mathcal{S}=\jj k$ gives, for both polarizations,
\begin{equation}
\rho_{R}(\beta)=\begin{cases}\left(\dfrac{k-\kappa}{k+\kappa}\right)^{2}, & \beta<k,\\[8pt] 1, & \beta>k,\end{cases}
\label{eq:rho-robin}
\end{equation}
which damps the propagating modes and leaves every evanescent mode undamped. For an evanescent mode $s$ is real and positive, so that $\rho_{\mathrm{TE}}<1$ requires $\operatorname{Re}\mathcal{S}>0$ and $\rho_{\mathrm{TM}}<1$ requires $\operatorname{Re}\mathcal{S}<0$. A symbol shared by the two polarizations therefore damps one evanescent family only by amplifying the other, and the Robin symbol $\mathcal{S}=\jj k$, which lies on the imaginary axis, leaves both undamped. This is the single-coefficient limitation of the Robin TC. SOTC-Full adds second-order tangential operators that act on the two polarizations separately, with constants that place one zero of each factor at a maximum transverse wavenumber $k_{\tau,p}^{\max}$ chosen from the mesh resolution \cite{rawat2010,peng2010nonconformal},
\begin{equation}
\rho_{\mathrm{SOTC},p}(\beta)=\rho_{R}(\beta)\left|\frac{s-\tilde{k}_{p}}{s+\tilde{k}_{p}}\right|^{2},
\qquad \tilde{k}_{p}=\sqrt{\big(k_{\tau,p}^{\max}\big)^{2}-k^{2}},\qquad p=\mathrm{TE},\mathrm{TM}.
\label{eq:rho-sotc}
\end{equation}
SOTC-TE \cite{peng2010one} places this zero in the TE polarization only and keeps the Robin value for TM. Beyond its zero, each factor returns to one, since the symbols grow like $\beta^{2}$ while $s$ grows like $\beta$. This rebound is common to every single-relation condition whose symbol is a rational function of $\beta^{2}$, which covers the Robin TC, the SOTCs and the Pad\'e-type conditions \cite{boubendir2012,elbouajaji2015}. For $\beta\gg k$ such a symbol grows at least like $\beta^{2}$ or stays bounded, so that it cannot follow $s\approx\beta$, and both factors in \eqref{eq:rho-scalar} tend to one, whatever its constants.

\paragraph{Two-channel condition:}
The two-channel TC transports, per polarization, three trace components for one modal amplitude, the tangential electric and magnetic fields and the normal flux, and imposes them weakly through the multiplier pairings. The receiving side therefore responds with the outgoing mode whose trace vector is the orthogonal projection of the transported one, and one full iteration multiplies the amplitude of each polarization by the squared cosine of the angle between the outgoing trace vectors $\mathbf{w}(s)$ and $\mathbf{w}(-s)$ of the two sides. By Table~\ref{tab:traces}, their inner product is $1+\beta^{2}/k^{2}-|s|^{2}/k^{2}$ and their squared norms are $1+\beta^{2}/k^{2}+|s|^{2}/k^{2}$ for both polarizations, where the three terms come from the tangential component that keeps its sign, the normal flux, and the tangential component that changes sign between the two sides. With $|s|^{2}=|\beta^{2}-k^{2}|$, the per-mode convergence factor of the two-channel TC is
\begin{equation}
\rho_{2}(\beta)=\left(\frac{k^{2}+\beta^{2}-|\beta^{2}-k^{2}|}{k^{2}+\beta^{2}+|\beta^{2}-k^{2}|}\right)^{2}
=\begin{cases}(\beta/k)^{4}, & \beta<k,\\ (k/\beta)^{4}, & \beta>k.\end{cases}
\label{eq:rho2}
\end{equation}
The factor \eqref{eq:rho2} is the same for both polarizations and decreases monotonically away from cutoff, with the fourth power of $\beta/k$ toward normal incidence and of $k/\beta$ in the evanescent range. It equals one only at the grazing mode $\beta=k$, where $s=0$ and no TC can separate the two sides \cite{lee2005}. The decay in the evanescent range comes from the normal flux. Its entries are the same on both sides and, with the wave-speed normalization of the flux coefficients, grow like $\beta/k$, as fast as the sign-changing tangential entries, so that their contributions to the inner product cancel each other up to a constant. The inner product thus stays at $2$ while the squared norms grow as $2\beta^{2}/k^{2}$, which yields the fourth-power decay of \eqref{eq:rho2}. This damping of the evanescent modes, which grows without bound with $\beta$ and which no single-relation condition with a rational symbol can provide, is the advantage that the normal flux brings to the two-channel TC.

\begin{table}[t]
\caption{Per-mode convergence factors of the half-space model, with $\kappa$ given by \eqref{eq:decay}.}
\label{tab:fourier}
\begin{tabular*}{\tblwidth}{@{}LLLL@{}}
\toprule
Transmission condition & Propagating, $\beta<k$ & Evanescent, $\beta>k$ & Deep-evanescent, $\beta\gg k$\\
\midrule
Robin & $\big((k-\kappa)/(k+\kappa)\big)^{2}$ & $1$ (stagnation) & $1$\\
SOTC-TE & $\big((k-\kappa)/(k+\kappa)\big)^{2}$ & tuned zero (TE), $1$ (TM) & $\to1$\\
SOTC-Full & $\big((k-\kappa)/(k+\kappa)\big)^{2}$ & tuned zeros (TE, TM) & $\to1$ (rebound)\\
Proposed two-channel & $(\beta/k)^{4}$ & $(k/\beta)^{4}$ & $(k/\beta)^{4}$\\
\bottomrule
\end{tabular*}
\end{table}

\begin{figure}[pos=t]
\centering
\includegraphics[width=\linewidth]{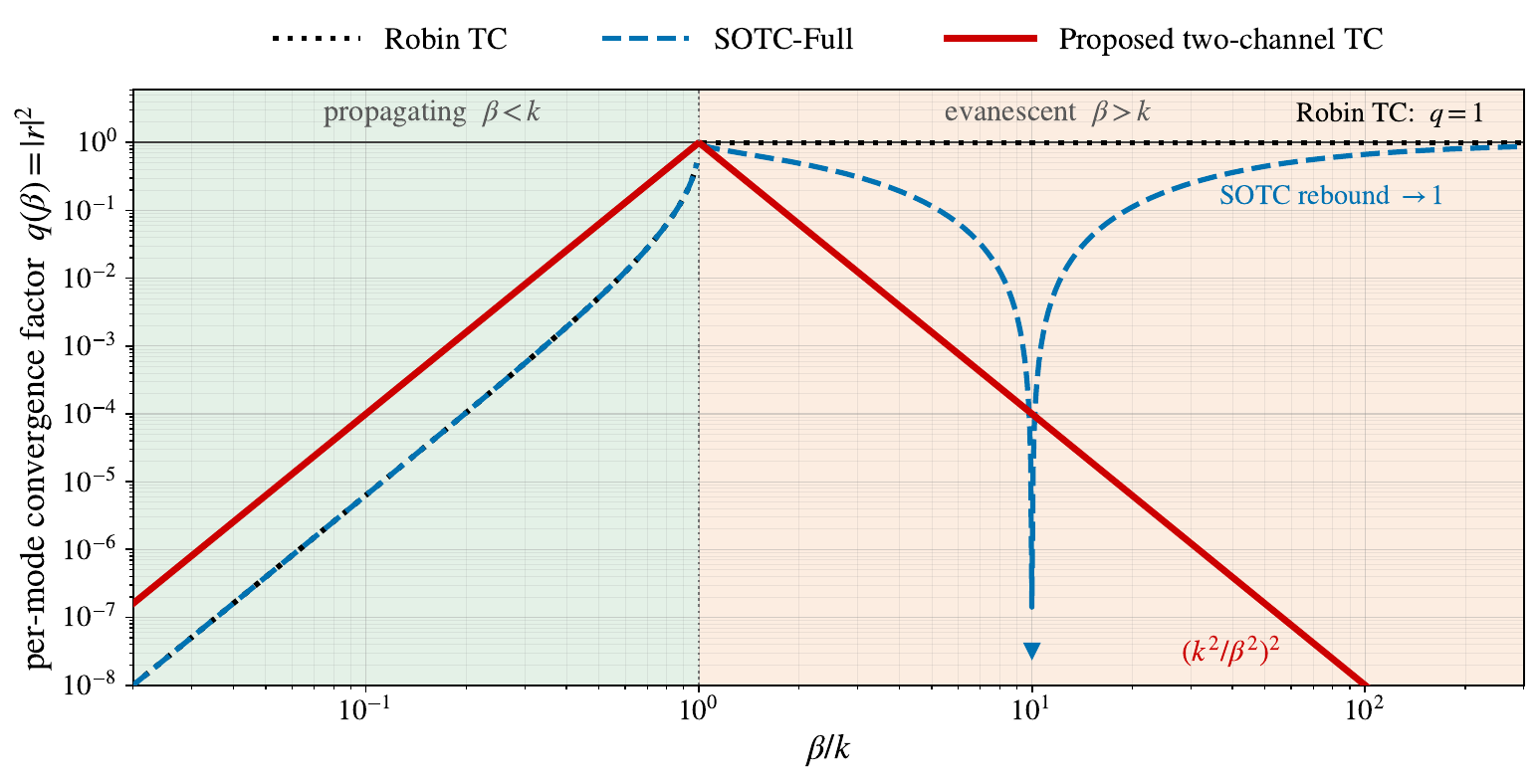}
\caption{Per-mode convergence factor $\rho(\beta)$ of the half-space model for the Robin TC, SOTC-Full with the zero at $\beta=10k$, and the proposed two-channel TC. In the evanescent range the Robin factor stays at one and the SOTC-Full factor returns to one in the deep-evanescent regime beyond its zero, whereas the two-channel factor decreases monotonically away from cutoff.}
\label{fig:fourier}
\end{figure}

Table~\ref{tab:fourier} summarizes the factors, and Fig.~\ref{fig:fourier} plots them. All the conditions damp the propagating modes. The advantage of the proposed two-channel TC appears in the evanescent range and is most pronounced in the deep-evanescent regime, where the single-relation conditions cannot damp these modes, whereas the two-channel TC damps them.

\subsection{The \fetifour system}\label{sec:tc-system}

This subsection presents the novel \fetifour approach proposed in this work. It consists of the FETI-DP system that results from imposing the two-channel TC in the mixed $\E$-$\B$ discretization and of the substructuring procedure that solves it. This system carries four Lagrange multipliers per interface and keeps the corner edges as primal unknowns, and its subdomain and corner unknowns are eliminated to leave a global interface equation.

The channel terms of the local matrices \eqref{eq:local-blocks} use the Gram matrix $\mb{N}^{(i)}_{B}$ of \eqref{eq:NB}, through which the normal magnetic flux is imposed directly on the face coefficients, and the Amp\`ere operator of Section~\ref{sec:tc-derivation}. Both matrices act only on the unknowns of the interfaces of $\Omega^{i}$ and are computed once before the iteration. The flux coefficients are fixed multiples of the local wave speed $v_{i}=1/\sqrt{\mu_{i}\varepsilon_{i}}$ of $\Omega^{i}$ on the interface, $a_{B,i}=\alpha_{B}v_{i}$ and $a_{D,i}=\alpha_{D}v_{i}$, with dimensionless constants $\alpha_{B}$ and $\alpha_{D}$. The flux rows $\mb{T}^{ji}_{q}$ of the exchange \eqref{eq:exchange} are built from the same matrices with the coefficients of the two sides added, which do not vanish.

The local problems \eqref{eq:local} and the exchange \eqref{eq:exchange} are assembled in the dual-primal manner \cite{farhat2001,li2007}. The coefficients of the corner edges $\mathcal{E}_{c}$ are kept as primal unknowns and assembled globally in $\vb{x}_{c}$, and all other coefficients, that is, the face coefficients and the edge coefficients off the corner edges, are collected subdomain by subdomain in $\vb{x}_{r}$. The subscripts $r$ and $c$ refer to this splitting throughout. The remainder block is the block diagonal matrix $\mb{K}_{rr}=\operatorname{blkdiag}_{i}\mb{A}^{(i)}_{rr}$, and the corner blocks are assembled as
\begin{equation}
\mb{K}_{cc}=\sum_{i}\mb{B}^{(i),T}_{c}\mb{A}^{(i)}_{cc}\mb{B}^{(i)}_{c},\qquad
\vb{f}_{c}=\sum_{i}\mb{B}^{(i),T}_{c}\vb{f}^{(i)}_{c},
\label{eq:assembly}
\end{equation}
where the signed Boolean matrix $\mb{B}^{(i)}_{c}$ extracts the corner coefficients of $\Omega^{i}$ from $\vb{x}_{c}$ with the orientation of their edges in $\Omega^{i}$. In the same way, $\mb{K}_{rc}$ stacks the blocks $\mb{A}^{(i)}_{rc}\mb{B}^{(i)}_{c}$, $\mb{K}_{cr}$ places the blocks $\mb{B}^{(i),T}_{c}\mb{A}^{(i)}_{cr}$ side by side, and $\mb{G}_{r}$ collects the channel loads $\mb{G}^{(i)}$. The exchange \eqref{eq:exchange} supplies the last block row, in which $\mb{T}_{r}$ and $\mb{T}_{c}$ collect the reoriented operators $\mb{P}^{ij}_{q}\mb{T}^{ji}_{q}$ and $\mb{D}_{\lambda}$ the multiplier blocks $(\mb{I},\mb{P}^{ij}_{q})$. The assembled system is
\begin{equation}
\begin{bmatrix}
\mb{K}_{rr} & \mb{K}_{rc} & \mb{G}_{r}\\
\mb{K}_{cr} & \mb{K}_{cc} & 0\\
\mb{T}_{r} & \mb{T}_{c} & \mb{D}_{\lambda}
\end{bmatrix}
\begin{bmatrix}\vb{x}_{r}\\ \vb{x}_{c}\\ \vb{\lambda}\end{bmatrix}
=
\begin{bmatrix}\vb{f}_{r}\\ \vb{f}_{c}\\ \vb{0}\end{bmatrix}.
\label{eq:block}
\end{equation}
Because $\mb{K}_{rr}$ is block diagonal, $\vb{x}_{r}$ is eliminated subdomain by subdomain with $\mb{Z}=\mb{K}_{rr}^{-1}$, that is, with one factorization per subdomain. This condenses \eqref{eq:block} onto $(\vb{x}_{c},\vb{\lambda})$ with the Schur-reduced blocks
\begin{equation}
\begin{aligned}
\mb{K}^{S}_{cc}&=\mb{K}_{cc}-\mb{K}_{cr}\mb{Z}\mb{K}_{rc}, &
\mb{G}^{S}_{c}&=-\mb{K}_{cr}\mb{Z}\mb{G}_{r},\\
\mb{T}^{S}_{c}&=\mb{T}_{c}-\mb{T}_{r}\mb{Z}\mb{K}_{rc}, &
\mb{D}^{S}_{\lambda}&=\mb{D}_{\lambda}-\mb{T}_{r}\mb{Z}\mb{G}_{r},
\end{aligned}
\label{eq:schur}
\end{equation}
and the reduced data $\vb{f}^{S}_{c}=\vb{f}_{c}-\mb{K}_{cr}\mb{Z}\vb{f}_{r}$ and $\vb{g}^{S}=-\mb{T}_{r}\mb{Z}\vb{f}_{r}$. Although the corner rows of \eqref{eq:block} carry no multipliers, the elimination of $\vb{x}_{r}$ couples them to the multipliers through $\mb{G}^{S}_{c}$. Eliminating $\vb{x}_{c}$ with the coarse matrix $\mb{K}^{S}_{cc}$ then gives the global interface equation of the \fetifour method,
\begin{equation}
\Ffour\,\vb{\lambda}=\dfour,\qquad
\Ffour=\mb{D}^{S}_{\lambda}-\mb{T}^{S}_{c}\big(\mb{K}^{S}_{cc}\big)^{-1}\mb{G}^{S}_{c},\qquad
\dfour=\vb{g}^{S}-\mb{T}^{S}_{c}\big(\mb{K}^{S}_{cc}\big)^{-1}\vb{f}^{S}_{c},
\label{eq:interface}
\end{equation}
which is solved by GMRES \cite{saad1986}. None of the subdomain inverses in this subsection is formed explicitly. They stand for solves with the subdomain and coarse factorizations computed once in the setup, so that GMRES needs only the action of $\Ffour$ on a vector. Equivalently, $\Ffour=\mb{D}_{\lambda}-\mb{T}\mb{K}^{-1}\mb{G}$ and $\dfour=-\mb{T}\mb{K}^{-1}\vb{f}$, where $\mb{K}$ is the $(r,c)$ block of \eqref{eq:block}, $\mb{T}=[\mb{T}_{r}\ \mb{T}_{c}]$, $\mb{G}=[\mb{G}_{r}^{T}\ 0]^{T}$ and $\vb{f}=[\vb{f}_{r}^{T}\ \vb{f}_{c}^{T}]^{T}$. For given multipliers, the first two block rows of \eqref{eq:block} determine the subdomain fields, and $\Ffour\vb{\lambda}-\dfour$ is the residual of the exchange \eqref{eq:exchange} evaluated with these fields.

The unknowns of \eqref{eq:interface} are the multipliers only, $2(N^{\Gamma}_{e}+N^{\Gamma}_{f})$ per interface, where $N^{\Gamma}_{e}$ is the number of interface edges off the corner edges and $N^{\Gamma}_{f}$ the number of interface faces. Since the corner edges carry no multipliers and every interface face belongs to exactly two subdomains, none of these unknowns is redundant, and the corner edges are treated as in other FETI-DP methods \cite{li2007}, without the auxiliary surface currents and charges of the SOTCs and the corner-edge penalties they require \cite{rawat2010,peng2010nonconformal}. One application of $\Ffour$ consists of one back-substitution per subdomain, one coarse solve with $\mb{K}^{S}_{cc}$, whose size is the number of corner edges and which propagates residual information through the corner edges to all subdomains, and the exchange \eqref{eq:exchange}, which couples only neighboring subdomains. After convergence, the fields follow from $\vb{x}_{c}=\big(\mb{K}^{S}_{cc}\big)^{-1}\big(\vb{f}^{S}_{c}-\mb{G}^{S}_{c}\vb{\lambda}\big)$
and the local back-substitution $\vb{x}_{r}=\mb{Z}\big(\vb{f}_{r}-\mb{K}_{rc}\vb{x}_{c}-\mb{G}_{r}\vb{\lambda}\big)$. Algorithm~\ref{alg:feti} summarizes the procedure.

\begin{algorithm}[t]
\caption{\fetifour solution procedure.}
\label{alg:feti}
\KwIn{mesh, partition $\{\Omega^{i}\}$, materials, frequency, and excitation}
\For(\tcp*[f]{in parallel}){each subdomain $\Omega^{i}$}{
  assemble $\mb{A}^{(i)}$, $\mb{G}^{(i)}$, the flux rows $\mb{T}^{ij}_{q}$ and $\vb{f}^{(i)}$ from \eqref{eq:local-blocks}, \eqref{eq:NB} and \eqref{eq:exchange}\;
  factorize $\mb{A}^{(i)}_{rr}$ and form, by local solves, the contributions of $\Omega^{i}$ to $\mb{K}^{S}_{cc}$, $\mb{G}^{S}_{c}$, $\mb{T}^{S}_{c}$, $\vb{f}^{S}_{c}$ and $\vb{g}^{S}$\;
}
assemble the corner blocks as in \eqref{eq:assembly} and factorize $\mb{K}^{S}_{cc}$\;
form $\dfour$ and, if the preconditioner is used, the interface blocks of Section~\ref{sec:precond}\;
solve $\Ffour\vb{\lambda}=\dfour$ by GMRES, each application of $\Ffour$ consisting of one back-substitution per subdomain, one coarse solve and the exchange \eqref{eq:exchange}, followed by Algorithm~\ref{alg:sgs} when preconditioned\;
recover $\vb{x}_{c}$ from the coarse problem and $\vb{x}_{r}$ by local back-substitution\
\end{algorithm}

\subsection{Double-sweep global preconditioner}\label{sec:precond}

The \fetifour method improves the convergence and the robustness of the iterative solution of the global interface equation through the two-channel TC that it imposes on the interfaces. This acceleration is physics-based and local. At every interface the TC transmits the tangential fields together with the normal fluxes and damps the propagating and evanescent interface modes in every exchange. Combining it with a preconditioner that accelerates the iteration globally, over the whole decomposition, improves the convergence and the robustness further. Sweeping and double-sweep preconditioners, developed for the Helmholtz equation and used with optimized Schwarz methods \cite{engquist2011,stolk2013,vion2014,vion2018,gander2019}, provide such a global acceleration. Their forward and backward sweeps carry the residual across all interfaces in a single application, along the path of the waves, whereas one application of the interface operator passes information only between neighboring subdomains and through the corner edges. To the best of our knowledge, the double-sweep preconditioner is applied here for the first time to the global interface equation \eqref{eq:interface} of FETI-DP. It takes the form of a block Gauss-Seidel preconditioner that is built from blocks of $\Ffour$ and is inexpensive to set up and to apply.

Let the interfaces be numbered $\Gamma_{1},\dots,\Gamma_{M}$ and let $\vb{\lambda}_{m}$ collect the four multiplier vectors of $\Gamma_{m}$, of length $n_{m}=2(N^{\Gamma_{m}}_{e}+N^{\Gamma_{m}}_{f})$. In this grouping $\Ffour$ is an $M\times M$ block matrix whose block $\mb{F}_{mn}$ is nonzero only if $\Gamma_{m}$ and $\Gamma_{n}$ belong to a common subdomain or are coupled through the coarse problem, and whose diagonal block $\mb{F}_{mm}$ is the interface operator of the two subdomains that share $\Gamma_{m}$, together with its coarse correction when corner edges are present. The interfaces are ordered by the indices of their two subdomains, first by the smaller and then by the larger index, so that for a chain of slabs numbered from the port the order is that of the cross sections, away from the excitation, and for a graph partition it follows the numbering of the subdomains. With $\mb{D}$, $\mb{L}$ and $\mb{U}$ the block diagonal, block lower and block upper parts of $\Ffour$ in this order, the block symmetric Gauss-Seidel preconditioner, the form that double sweeps take on interface unknowns \cite{bouziani2023}, is
\begin{equation}
\mb{M}^{-1}=\big(\mb{D}+\mb{U}\big)^{-1}\mb{D}\big(\mb{D}+\mb{L}\big)^{-1}.
\label{eq:sgs}
\end{equation}
Its application is a forward sweep through the interfaces in this order, followed by a backward sweep in the reverse order (Algorithm~\ref{alg:sgs}). On a chain of slabs numbered from the port, the forward sweep carries the residual outward as the transmitted wave does and the backward sweep carries it back as the reflections do. In this case $\Ffour$ is block tridiagonal, and the two sweeps invert it up to the reflections that the TC leaves at the interfaces. The two-channel TC keeps these reflections small away from cutoff (Section~\ref{sec:tc-analysis}), so that the local and the global acceleration reinforce each other. In the double-sweep form used in this work, $\mb{L}$ and $\mb{U}$ keep only the couplings $\mb{F}_{m,m\pm1}$ between consecutive interfaces of the ordering, as in Algorithm~\ref{alg:sgs}.

\begin{algorithm}[t]
\caption{Application of the double-sweep preconditioner, $\vb{v}\leftarrow\mb{M}^{-1}\vb{r}$.}
\label{alg:sgs}
\KwIn{residual $\vb{r}=(\vb{r}_{1},\dots,\vb{r}_{M})$, factorized blocks $\mb{F}_{mm}$ and blocks $\mb{F}_{m,m\pm1}$ in the ordering of the interfaces}
$\vb{v}\leftarrow\vb{r}$\;
\For(\tcp*[f]{forward sweep}){$m=1,\dots,M$}{
  \lIf{$m>1$}{$\vb{v}_{m}\leftarrow\vb{v}_{m}-\mb{F}_{m,m-1}\vb{v}_{m-1}$}
  $\vb{v}_{m}\leftarrow\mb{F}_{mm}^{-1}\vb{v}_{m}$\;
}
\lFor{$m=1,\dots,M$}{$\vb{v}_{m}\leftarrow\mb{F}_{mm}\vb{v}_{m}$}
\For(\tcp*[f]{backward sweep}){$m=M,\dots,1$}{
  \lIf{$m<M$}{$\vb{v}_{m}\leftarrow\vb{v}_{m}-\mb{F}_{m,m+1}\vb{v}_{m+1}$}
  $\vb{v}_{m}\leftarrow\mb{F}_{mm}^{-1}\vb{v}_{m}$\;
}
\end{algorithm}

The preconditioner is inexpensive to set up and to apply. Its blocks are sub-blocks of the interface operator. The blocks of $\Gamma_{m}$ follow in the setup from $n_{m}$ right-hand-side back-substitutions in the two subdomains of $\Gamma_{m}$ and in the coarse problem, with the existing factorizations, and the only new factorizations are those of the $M$ diagonal blocks, which are small two-dimensional interface blocks and independent of each other. Since $n_{m}$ is of the order of the interface size, $O((N/N_{s})^{2/3})$ for subdomains of $N/N_{s}$ unknowns, both the back-substitutions and the factorization of one interface take $O((N/N_{s})^{2})$ operations, no more than the factorization of a subdomain. One application involves no subdomain solve and takes $O(\sum_{m}n_{m}^{2})$ operations, of the same order as one application of $\Ffour$. For a fixed subdomain size, the local work of the setup and of the application therefore grows linearly with the number of interfaces, and the blocks of different interfaces are formed and factorized independently. The preconditioner is applied on the left and is fixed during the iteration, so that standard GMRES applies, and the converged fields agree with those of the unpreconditioned iteration. Combined with the two-channel TC, it yields iteration counts that are nearly independent of the number of subdomains (Section~\ref{sec:res-scaling}). 

The preconditioner can also be built in its full block symmetric Gauss-Seidel form, in which $\mb{L}$ and $\mb{U}$ keep all the blocks $\mb{F}_{mn}$ below and above the diagonal, including the couplings between non-consecutive interfaces and those through the coarse problem. This form uses the same factorized diagonal blocks and needs no additional factorization, but its sweeps require all the blocks of $\Ffour$ to be stored, so that it is an option when the memory permits. In our tests it gives somewhat lower iteration counts on general partitions, whereas its robustness with respect to the number of subdomains is close to that of the double-sweep form used in this work. On a chain of slabs the two forms coincide, since $\Ffour$ is then block tridiagonal.

\subsection{Computational cost and scalability}\label{sec:cost}

\paragraph{Cost relative to vector-wave-equation DDMs:}

FETI-DP methods based on the second-order vector wave equation carry the electric field intensity as the only subdomain unknown \cite{li2006,li2007,xue2014}. The mixed discretization adds the face unknowns of the magnetic flux density to these edge unknowns, so that both edges and faces carry primal unknowns, in the subdomains and on the interfaces. This roughly doubles the number of unknowns, by a factor that depends only on the mesh, without any additional subdomain solve. As the numerical experiments of Section~\ref{sec:results} show, the significantly improved convergence more than compensates for this overhead. In the numerical experiments, the two-channel TC reduces the iteration count by factors of three to twenty, and with the double-sweep preconditioner by up to two orders of magnitude. The total solution time therefore significantly decreases, the more so the harder the problem (Section~\ref{sec:res-accuracy}).

\paragraph{Optimal number of subdomains:}
The subdomains are factorized once by a sparse direct solver, independently of each other, and the global interface equation is solved iteratively. The number of subdomains $N_{s}$ then sets a simple trade-off. With many subdomains the factorizations are small and inexpensive, but the global interface equation grows. With few subdomains the interface equation is small, but the factorizations become expensive.
 
Consider $N$ unknowns partitioned in all three directions into $N_{s}$ compact subdomains of $n=N/N_{s}$ unknowns, such as METIS produces \cite{karypis1997}. A subdomain then has $O(n^{2/3})$ interface unknowns, so that the interface equation has $N_{\lambda}=O(N_{s}n^{2/3})=O(N^{2/3}N_{s}^{1/3})$ multipliers, while the corner problem, with $O(n^{1/3})$ unknowns per subdomain, is of lower order and is omitted. If the interface equation were also solved directly, and the sparse factorization of a subdomain took $O(n^{2})$ operations, as with a nested-dissection ordering of a three-dimensional mesh \cite{george1973,lipton1979}, and the factorization of the dense interface matrix $O(N_{\lambda}^{3})$ operations, the total number of operations would be
\begin{equation}
C(N_{s})=c_{1}N_{s}\Big(\frac{N}{N_{s}}\Big)^{2}+c_{2}\Big(N_{s}\Big(\frac{N}{N_{s}}\Big)^{2/3}\Big)^{3}=c_{1}\frac{N^{2}}{N_{s}}+c_{2}N^{2}N_{s},
\label{eq:cost}
\end{equation}
and setting $dC/dN_{s}=-c_{1}N^{2}/N_{s}^{2}+c_{2}N^{2}$ to zero gives
\begin{equation}
N_{s}^{\ast}=\Big(\frac{c_{1}}{c_{2}}\Big)^{1/2}.
\label{eq:Nsopt}
\end{equation}
 
\paragraph{Effect of the transmission condition:}
In FETI-DP, however, the interface equation is solved iteratively, and the second term of \eqref{eq:cost} is replaced by the cost of the iteration. The TC enters this trade-off through the iteration count $N_{\mathrm{it}}$, which matters in two ways. It sets the cost of the interface equation directly, since every iteration costs one back-substitution per subdomain, one corner solve and an orthogonalization that grows with the number of previous iterations. GMRES converges in at most $N_{\lambda}$ iterations \cite{saad1986}, and in this worst case the orthogonalization alone costs $O(N_{\lambda}^{3})$ operations, as much as the direct solution of the interface equation. The iterative solution therefore pays off only if the TC keeps $N_{\mathrm{it}}$ far below $N_{\lambda}$. The iteration count also sets the scalability of the method, through its growth $N_{\mathrm{it}}\propto N_{s}^{\gamma}$ with the number of subdomains, which decides whether the partition can be refined as the problem grows. A good TC makes the iteration count insensitive to the number of subdomains, with $\gamma$ close to zero, so that the partition can be refined without additional iterations and the solution time is set by the subdomain factorizations. With a poor TC the iteration count grows with the number of subdomains, every refinement of the partition is paid for with more iterations, and the method scales poorly. The double-sweep preconditioner of Section~\ref{sec:precond} lowers the iteration count and its growth further, at the cost of its setup and sweeps. The exponent $\gamma$ thus measures the scalability of the iteration with respect to the partition. Section~\ref{sec:res-scaling} determines it for the compared TCs, $\gamma=0.88$ for the Robin TC and $0.75$ for SOTC-Full against $0.35$ for the proposed TC and $0.19$ for the proposed preconditioned TC, and Section~\ref{sec:results} discusses the resulting iteration counts and solution times. Beyond the rapid convergence and the robustness with respect to the number of subdomains that the numerical experiments demonstrate, this analysis shows that in FETI-DP methods, where the interface equation is solved iteratively, the choice of the TC strongly affects the computational scalability of the whole algorithm. With its small exponent $\gamma$, the proposed TC considerably improves this scalability, paving the way for scalable iterative DDMs.

\section{Numerical experiments}\label{sec:results}

This section evaluates the \fetifour method on a range of large and multiscale electromagnetic problems, from waveguide benchmarks to an X-band filter, multilayer printed circuit boards, photonic bandgap structures, and a Vivaldi antenna array with a radome. It is compared with the Robin \fetitwo method \cite{li2007}, the standard FETI-DP method for Maxwell's equations, and with FETI-DP using SOTC-Full \cite{peng2010nonconformal,xue2014}, the second-order TC that targets both the TE and the TM evanescent modes. The comparison measures the GMRES iteration count and its growth with the number of subdomains, with and without the double-sweep preconditioner of Section~\ref{sec:precond}. Section~\ref{sec:res-setup} describes the setup, Sections~\ref{sec:res-waveguide} to \ref{sec:res-vivaldi} present the examples, Section~\ref{sec:res-continuity} compares the continuity of the tangential fields and normal fluxes across the interfaces, Section~\ref{sec:res-scaling} studies the scalability with respect to the number of subdomains, and Section~\ref{sec:res-accuracy} compares the overall accuracy and the solution time.

\subsection{Setup and conventions}\label{sec:res-setup}

The three TCs are compared under identical settings. In every example they use the mixed $\E$-$\B$ discretization on the same conformal tetrahedral mesh, the same subdomain partition, the same direct solver for the subdomain problems and the same Krylov solver for the global interface equation, GMRES \cite{saad1986}, started from a zero initial guess. The solver parameters may differ from one problem to another but are identical for all TCs within each problem. Structured partitions cut the mesh along coordinate planes, and graph partitions are produced by METIS \cite{karypis1997}. The iteration is run down to a relative residual of $10^{-10}$, the stopping tolerance unless stated otherwise, and the level $10^{-6}$, common in engineering practice, is marked in the convergence plots. The preconditioner of Section~\ref{sec:precond} is applied to all three TCs where indicated, and the residual is then that of the preconditioned equation. Accuracy is assessed against the Robin solution and, where available, against analytical or semi-analytical references, and the jumps of the tangential electric field and of the normal magnetic flux are measured at every interface degree of freedom. The numerical experiments were run on single nodes of the Pitzer cluster of the Ohio Supercomputer Center.

\subsection{Waveguide benchmarks}\label{sec:res-waveguide}

The first examples are waveguide benchmarks of moderate size, with analytical or semi-analytical reference solutions and systematically varied partitions. They serve as controlled experiments that provide an initial comparison of the proposed TC with the conventional TCs and insight into their convergence, before the large multiscale problems of the following subsections. A WR-90 rectangular waveguide of length $80$ mm operating at $8.2$ GHz is excited in the dominant TE$_{10}$ mode at the input port, matched at the output port and bounded by PEC walls elsewhere. It is partitioned into $40$ uniform slabs of width $2$ mm, into $30$ irregular slabs of random width between $0.8$ and $18.8$ mm, and by METIS into $16$ subdomains whose interfaces cut the guide in all three directions and meet along corner edges. Two further guides introduce discontinuities, a ridge-loaded guide, whose cross section narrows to half its width over a ridge section, in $40$ subdomains, and an L-shaped guide with a right-angle H-plane bend, in $40$ and $100$ subdomains. The slab partitions have no corner edges and therefore isolate the effect of the TC. The meshes have edge lengths from $\lambda_{0}/50$ to $\lambda_{0}/15$, where $\lambda_{0}$ is the free-space wavelength, and between about $140{,}000$ and $220{,}000$ unknowns. GMRES is restarted every $120$ iterations, and the reported iteration counts are totals over all restart cycles. All conditions converge to the same solution. For the uniform slabs, the solutions with the Robin and the proposed TCs agree with the analytical TE$_{10}$ field to about $99.5\%$ in the relative $L^{2}$ norm. Their relative $L^{2}$-norm difference is only $1.1\times10^{-7}$, and in the other examples this difference stays below $10^{-6}$.

Table~\ref{tab:wg} lists the iteration counts to the $10^{-6}$ residual tolerance without the preconditioner. The proposed TC needs between about $3.5$ and $9$ times fewer iterations than the Robin TC and between about $2.5$ and $6$ times fewer than SOTC-Full, with the largest gains on the irregular slabs and on the L-shaped guide with $100$ subdomains. The two slab partitions show the robustness with respect to the subdivision. The thin slabs of the irregular partition couple through evanescent modes, which the Robin TC leaves undamped. The Robin count therefore grows from $198$ to $247$ iterations and the SOTC-Full count from $146$ to $176$, whereas the proposed TC, which damps these modes the more strongly the more evanescent they are (Section~\ref{sec:tc-analysis}), converges in $34$ iterations instead of $57$. The proposed TC is also the least sensitive to the number of subdomains. From $40$ to $100$ subdomains of the L-shaped guide the Robin count grows by about $58\%$, the SOTC-Full count by $53\%$ and the proposed one by only $10\%$.

\begin{table}[t]
\caption{GMRES iterations to the $10^{-6}$ tolerance for the waveguide benchmarks,
without the preconditioner.}
\label{tab:wg}
\begin{tabular*}{\tblwidth}{@{}LCCCC@{}}
\toprule
Configuration & $N_{s}$ & Robin TC & SOTC-Full & Proposed TC\\
\midrule
WR-90 guide, uniform slabs & 40 & 198 & 146 & 57\\
WR-90 guide, irregular slabs & 30 & 247 & 176 & 34\\
WR-90 guide, METIS & 16 & 196 & 131 & 29\\
Ridge-loaded guide & 40 & 184 & 142 & 41\\
L-shaped guide & 40 & 226 & 144 & 42\\
L-shaped guide & 100 & 357 & 221 & 46\\
\bottomrule
\end{tabular*}
\end{table}

The METIS partitions with many subdomains, in which the interfaces meet along numerous corner edges, test the robustness with respect to the number of subdomains together with the preconditioner, now to the $10^{-10}$ tolerance (Table~\ref{tab:wg-metis}). From $40$ to $250$ subdomains of the WR-90 waveguide the Robin count grows from $234$ to $1184$ iterations, and from $45$ to $220$ subdomains of the L-shaped guide from $318$ to $1096$. SOTC-Full lowers these counts by about $20$ to $70\%$. The proposed TC needs only $36$ to $83$ iterations, between about $5$ and $14$ times fewer than the Robin TC, and the proposed preconditioned TC converges in $8$ to $14$ iterations in every case, nearly independently of the partition.

\begin{table}[t]
\caption{GMRES iterations to $10^{-10}$ for the waveguide benchmarks partitioned by
METIS into many subdomains.}
\label{tab:wg-metis}
\begin{tabular*}{\tblwidth}{@{}LCCCCC@{}}
\toprule
Configuration & $N_{s}$ & Robin TC & SOTC-Full & Proposed TC & Proposed preconditioned TC\\
\midrule
WR-90 guide & 40 & 234 & 106 & 36 & 8\\
WR-90 guide & 250 & 1184 & 344 & 82 & 14\\
L-shaped guide & 45 & 318 & 254 & 61 & 8\\
L-shaped guide & 220 & 1096 & 541 & 83 & 9\\
\bottomrule
\end{tabular*}
\end{table}

\subsection{X-band bandpass waveguide filter}\label{sec:res-filter}

\begin{figure}[pos=t]
\centering
\begin{tikzpicture}[x=0.00345\linewidth,y=0.00345\linewidth,font=\scriptsize]
\definecolor{filterguide}{gray}{0.90}
\definecolor{filterwide}{RGB}{250,214,165}
\definecolor{filteriris}{RGB}{190,40,40}
\foreach \a/\b in {0/10,12.45/29.65,33.91/52.43,92.15/110.79,117.13/135.8,175.84/194.31,198.02/215.24,217.1/227.1}
  \fill[filterguide] (\a,15.3) rectangle (\b,43.8);
\foreach \a/\b in {54.66/89.36,138.75/173.8}
  \fill[filterwide] (\a,0) rectangle (\b,43.8);
\foreach \a/\b in {29.65/33.91,52.43/54.66,89.36/92.15,110.79/117.13,135.8/138.75,173.8/175.84,194.31/198.02}
  \fill[filteriris] (\a,23.15) rectangle (\b,35.95);
\foreach \a/\b in {10/12.45,215.24/217.1}
  \fill[filteriris] (\a,21.49) rectangle (\b,37.61);
\draw[line width=0.5pt,line join=round] (0,43.8) -- (10,43.8) -- (10,37.61) -- (12.45,37.61) -- (12.45,43.8) -- (29.65,43.8) -- (29.65,35.95) -- (33.91,35.95) -- (33.91,43.8) -- (52.43,43.8) -- (52.43,35.95) -- (54.66,35.95) -- (54.66,43.8) -- (89.36,43.8) -- (89.36,35.95) -- (92.15,35.95) -- (92.15,43.8) -- (110.79,43.8) -- (110.79,35.95) -- (117.13,35.95) -- (117.13,43.8) -- (135.8,43.8) -- (135.8,35.95) -- (138.75,35.95) -- (138.75,43.8) -- (173.8,43.8) -- (173.8,35.95) -- (175.84,35.95) -- (175.84,43.8) -- (194.31,43.8) -- (194.31,35.95) -- (198.02,35.95) -- (198.02,43.8) -- (215.24,43.8) -- (215.24,37.61) -- (217.1,37.61) -- (217.1,43.8) -- (227.1,43.8) -- (227.1,15.3) -- (217.1,15.3) -- (217.1,21.49) -- (215.24,21.49) -- (215.24,15.3) -- (198.02,15.3) -- (198.02,23.15) -- (194.31,23.15) -- (194.31,15.3) -- (175.84,15.3) -- (175.84,23.15) -- (173.8,23.15) -- (173.8,0) -- (138.75,0) -- (138.75,23.15) -- (135.8,23.15) -- (135.8,15.3) -- (117.13,15.3) -- (117.13,23.15) -- (110.79,23.15) -- (110.79,15.3) -- (92.15,15.3) -- (92.15,23.15) -- (89.36,23.15) -- (89.36,0) -- (54.66,0) -- (54.66,23.15) -- (52.43,23.15) -- (52.43,15.3) -- (33.91,15.3) -- (33.91,23.15) -- (29.65,23.15) -- (29.65,15.3) -- (12.45,15.3) -- (12.45,21.49) -- (10,21.49) -- (10,15.3) -- (0,15.3) -- cycle;
\foreach \x/\y/\n in {21.05/29.55/1,43.17/29.55/2,72.01/21.9/3,101.47/29.55/4,126.465/29.55/5,156.275/21.9/6,185.075/29.55/7,206.63/29.55/8}
  \node[font=\footnotesize] at (\x,\y) {\n};
\foreach \x/\l in {5/10,21.05/17.20,43.17/18.52,72.01/34.70,101.47/18.64,126.465/18.67,156.275/35.05,185.075/18.47,206.63/17.22,222.1/10}
  \node[anchor=south,inner sep=1.5pt] at (\x,44.2) {\l};
\foreach \x/\l in {11.225/2.45,31.78/4.26,53.545/2.23,90.755/2.79,113.96/6.34,137.275/2.95,174.82/2.04,196.165/3.71,216.17/1.86}
  \node[anchor=west,rotate=90,inner sep=1.5pt] at (\x,44.2) {\l};
\draw[-{Stealth[length=1.8mm]},semithick] (-17,29.55) -- (-1.5,29.55);
\node[anchor=south,align=center,font=\footnotesize] at (-10,31) {Port 1\\TE$_{10}$};
\draw[-{Stealth[length=1.8mm]},semithick] (228.6,29.55) -- (244.1,29.55);
\node[anchor=south,align=center,font=\footnotesize] at (237,31) {Port 2\\matched};
\draw[black!55] (0,13.3) -- (0,-9.5) (227.1,13.3) -- (227.1,-9.5);
\draw[{Stealth[length=1.6mm]}-{Stealth[length=1.6mm]}] (0,-6.5) -- (227.1,-6.5) node[midway,fill=white,inner sep=2pt,font=\footnotesize] {227.1 mm = 6.21$\lambda_{0}$};
\end{tikzpicture}
\caption{Top view of the X-band bandpass waveguide filter of \cite{paraschos2012}, drawn to scale, with the WR-112 sections in gray, the two wide cavities in orange and the nine irises in red. The cavities are numbered from $1$ to $8$, and the numbers above the outline are the section lengths in mm. All sections are $12.62$ mm high. The wide cavities share one side wall with the guide, and the irises are centered on the guide axis.}
\label{fig:filter-dims}
\end{figure}
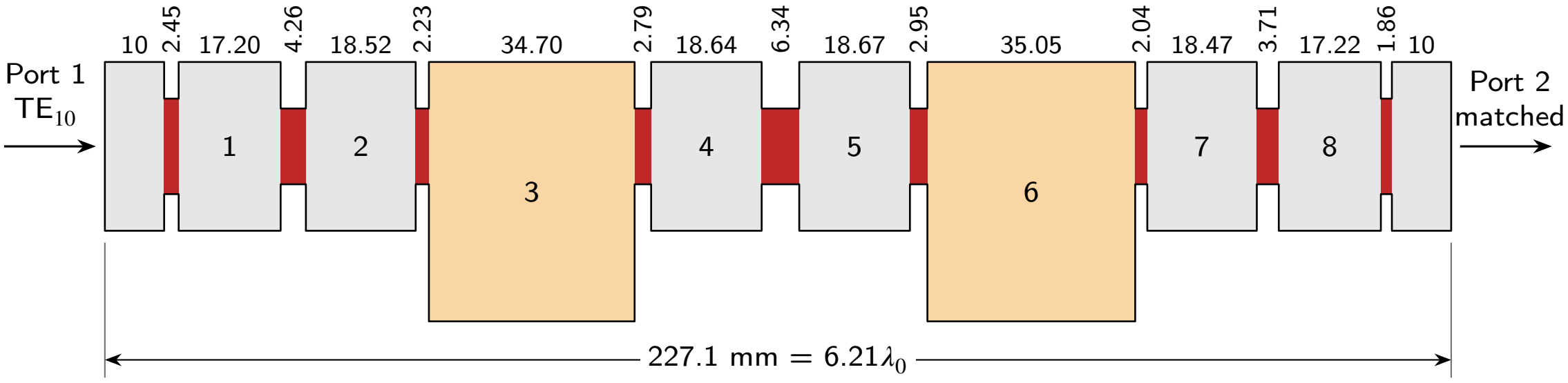

\begin{figure}[pos=t]
\centering
\includegraphics[width=0.95\linewidth]{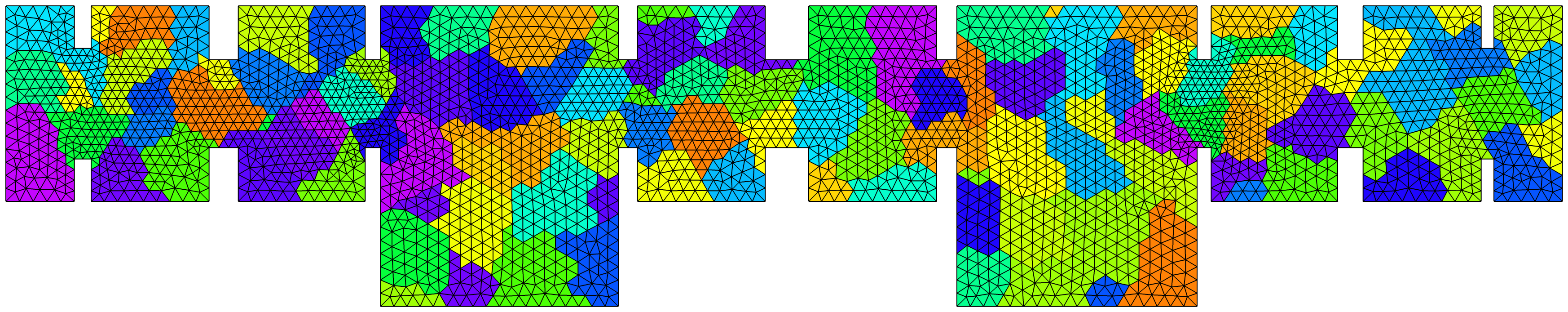}\\[3pt]
\includegraphics[width=0.95\linewidth]{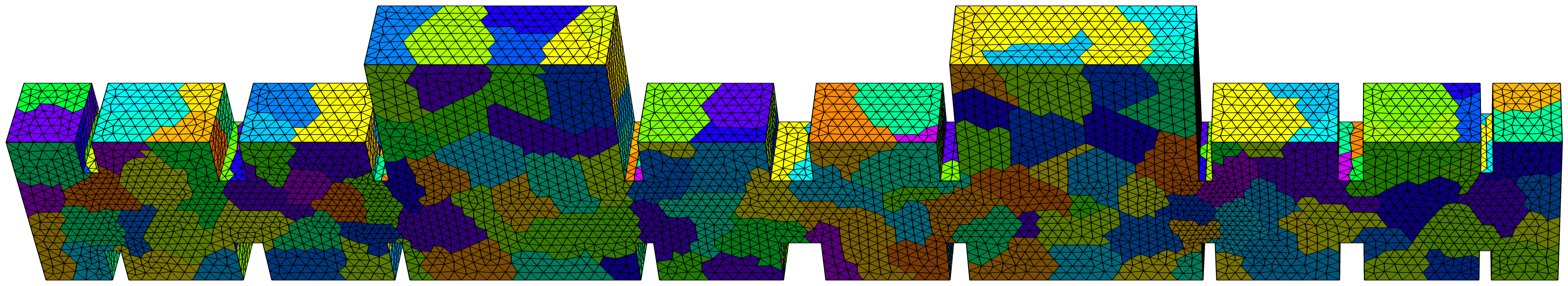}
\caption{METIS partition of the X-band bandpass waveguide filter into $200$ subdomains, top and oblique views, shown on a coarser mesh for visualization.}
\label{fig:filter-geo}
\end{figure}

The X-band bandpass waveguide filter previously considered in~\cite{paraschos2012} is an iris-coupled filter designed for high-power satellite communication, with a passband from $7.9$ to $8.4$ GHz, and is simulated here at $8.2$ GHz. It is built in a WR-112 waveguide, is $227$ mm long, about six free-space wavelengths at this frequency, and includes eight cavities, two of them widened from $28.5$ to $43.8$ mm, coupled through nine inductive irises between $1.86$ and $6.34$ mm thick (Fig.~\ref{fig:filter-dims}). At $8.2$ GHz the iris apertures are below cutoff, so that the cavities couple through evanescent fields that decay by $0.80$ to $1.52$ dB/mm (Table~\ref{tab:filter-sections}). The filter thus combines multiscale features with strong evanescent fields in its irises. Problems of this kind are a challenge for iterative DDMs~\cite{paraschos2012}, and such difficulties have motivated direct-solver-based DDMs~\cite{moshfegh2016,moshfegh2019}. The filter, discretized with about $1.4$ million unknowns, is partitioned by METIS into $200$ subdomains (Fig.~\ref{fig:filter-geo}). The partition is volumetric, with interfaces that cut the filter through its thickness and meet along numerous corner edges. GMRES is restarted every $1000$ iterations, and the reported iteration counts are totals over all restart cycles.

\begin{figure}[pos=t]
\centering
\includegraphics[width=0.8\linewidth]{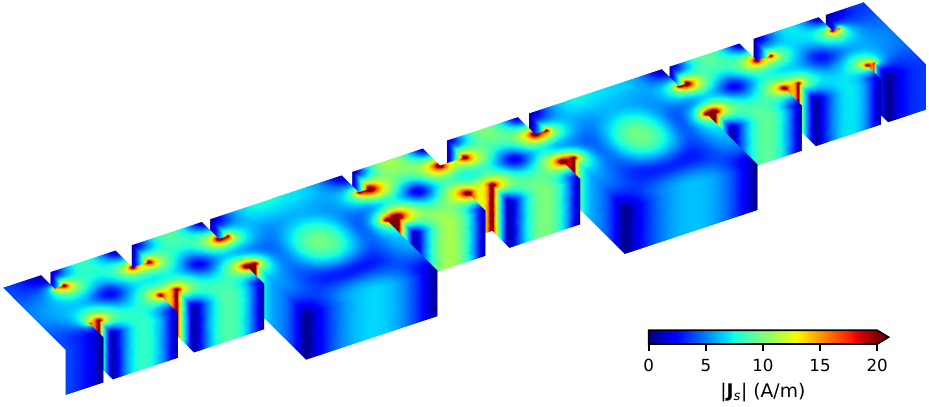}
\caption{View of the magnitude of the surface current density $|\mathbf{J}_{s}|$ on the walls of the X-band bandpass waveguide filter at $8.2$ GHz, computed with the proposed TC for a TE$_{10}$ wave incident at port~1 with a power of $1$ W. Port~1 is at the lower left, and the color scale is saturated at $20$ A/m, a value exceeded only near the edges of the irises.}
\label{fig:filter-field}
\end{figure}

The surface current density on the walls of the filter, computed with the proposed TC-based FETI method, is shown in Fig.~\ref{fig:filter-field}. The current builds up in the resonating cavities and peaks at the edges of the irises, where the fields are singular. On the broad walls of the WR-112 cavities, the current has a minimum near the center of each cavity, as in the TE$_{101}$ resonance of a rectangular cavity. In the wide cavities, where the TE$_{20}$ mode also propagates, the pattern is reversed, with a maximum near the center. At $8.2$ GHz, about $99\%$ of the incident power is transmitted to port~2, as expected in the pass-band. The interfaces of the partition cut through the cavities and irises, so that the interface iteration has to transmit these resonant and evanescent fields.

\begin{table}[t]
\caption{Cross sections of the filter of Fig.~\ref{fig:filter-dims} and their behavior at $8.2$ GHz. The attenuation in the irises is that of the evanescent TE$_{10}$ mode.}
\label{tab:filter-sections}
\begin{tabular*}{\tblwidth}{@{}LCCL@{}}
\toprule
Section & Width (mm) & TE$_{10}$ cutoff (GHz) & At $8.2$ GHz\\
\midrule
WR-112 guide (ports and cavities 1, 2, 4, 5, 7, 8) & 28.5 & 5.26 & TE$_{10}$ propagates\\
Wide cavities 3 and 6 & 43.8 & 3.42 & TE$_{10}$ and TE$_{20}$ propagate\\
Irises 2 to 8 & 12.8 & 11.71 & below cutoff, $1.52$ dB/mm\\
Irises 1 and 9 & 16.12 & 9.30 & below cutoff, $0.80$ dB/mm\\
\bottomrule
\end{tabular*}
\end{table}

\begin{figure}[pos=t]
\centering
\includegraphics[width=0.95\linewidth]{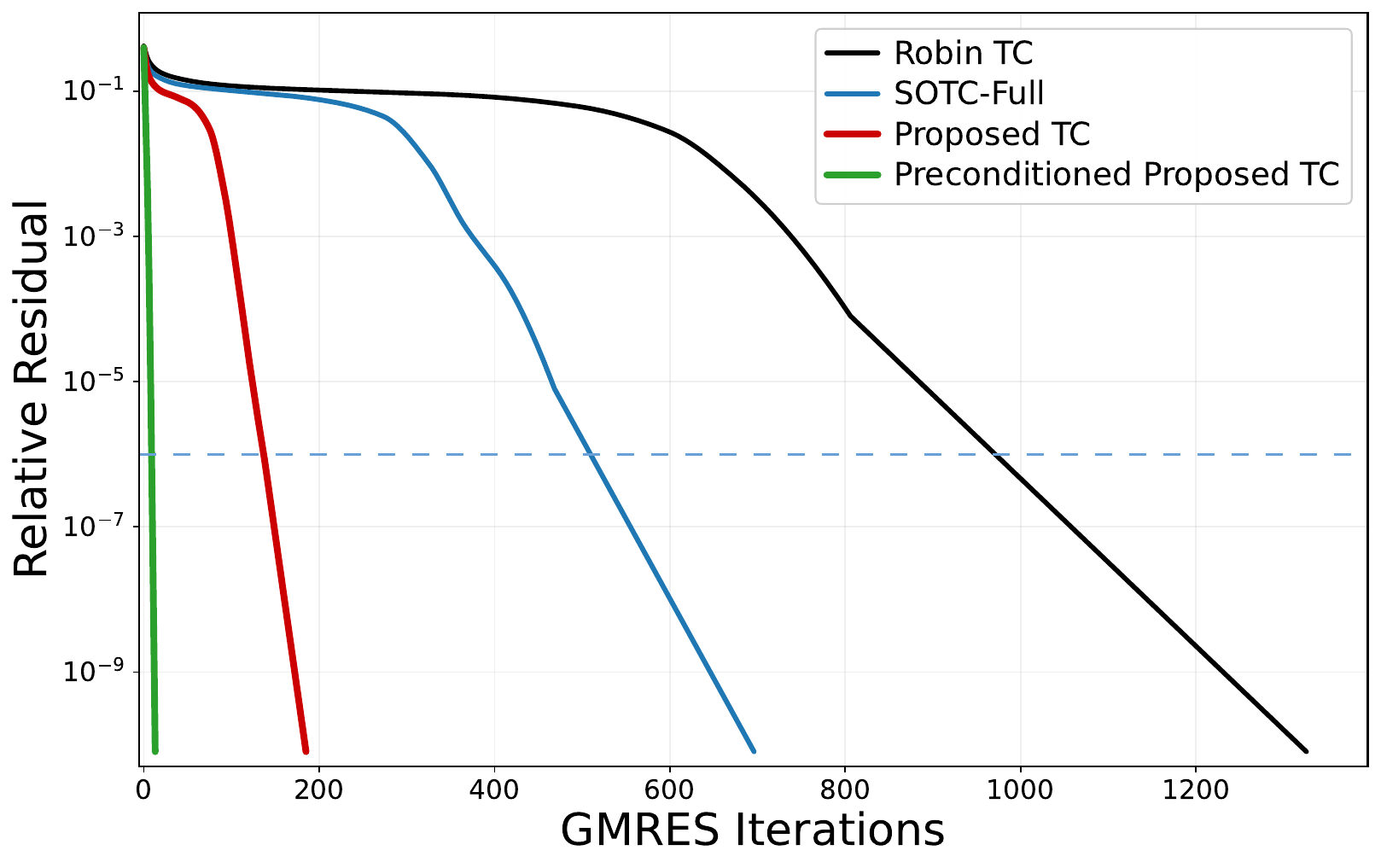}
\caption{Convergence histories of the global interface equation for the X-band
bandpass filter partitioned into $200$ subdomains. The dashed line marks the $10^{-6}$
tolerance.}
\label{fig:filter-conv}
\end{figure}

Figure~\ref{fig:filter-conv} shows the convergence histories. The Robin TC and SOTC-Full reach the $10^{-6}$ tolerance after $971$ and $510$ iterations. The proposed TC reaches it after $137$ iterations, and the proposed preconditioned TC after $9$, more than a hundred times fewer than the Robin TC. At the stopping tolerance of $10^{-10}$, the GMRES iteration counts are $1318$, $692$, $184$ and $13$ for the Robin TC, SOTC-Full, the proposed TC and the proposed preconditioned TC, respectively. As seen in Fig.~\ref{fig:filter-conv}, the proposed TC converges much faster than the conventional TCs.

Table~\ref{tab:filter} lists the iteration counts for the METIS partitions of the filter into $70$, $110$, $150$ and $200$ subdomains. From $70$ to $200$ subdomains, the Robin count more than doubles, from $545$ to $1318$ iterations, and the SOTC-Full count nearly doubles, from $382$ to $692$. The proposed count grows only by about $30\%$, from $141$ to $184$, so that the proposed TC needs about $4$ to $7$ times fewer iterations than the Robin TC and about $3$ to $4$ times fewer than SOTC-Full, with gains that increase with the number of subdomains. The proposed preconditioned TC converges in $9$ to $13$ iterations.

\begin{table}[t]
\caption{GMRES iterations to a relative residual of $10^{-10}$ for the X-band waveguide filter partitioned by METIS into $N_{s}$ subdomains.}
\label{tab:filter}
\begin{tabular*}{\tblwidth}{@{}CCCCC@{}}
\toprule
$N_{s}$ & Robin TC & SOTC-Full & Proposed TC & Proposed preconditioned TC\\
\midrule
70 & 545 & 382 & 141 & 9\\
110 & 750 & 454 & 153 & 10\\
150 & 965 & 595 & 165 & 11\\
200 & 1318 & 692 & 184 & 13\\
\bottomrule
\end{tabular*}
\end{table}

\subsection{Multilayer printed circuit boards}\label{sec:res-pcb}

Multilayer printed circuit boards are among the most demanding problems for iterative DDMs~\cite{shao2011,lu2024precond,lu2024direct}. Their dielectric layers, traces, ground planes and vias range in size from the thickness of the copper layers to that of the board, so that the mesh is strongly multiscale. Closely spaced ports, traces and vias interact through strong evanescent fields, which the interfaces cut wherever they cross the board. On such boards, iterative DDMs with the conventional TCs converge slowly or stagnate. The remedies proposed so far either add preconditioners that are expensive to build and require significant additional memory and setup time, often together with highly problem-specific partitioning and algorithmic approaches \cite{paraschos2012,lu2024precond}, or abandon the iteration altogether in favor of direct-solver-based DDMs~\cite{moshfegh2016,moshfegh2019,makris2022,lu2024direct}. Both work around the TC rather than improve it.

Two four-layer boards with lossless FR4 dielectric ($\varepsilon_{r}=4.4$) are considered. The copper is modeled as a perfect electric conductor. Each port is a small rectangle on the edge of the board that spans the dielectric between its trace and the level of the nearest ground plane and is slightly wider than the trace. Port~$1$ is driven by a prescribed electric field, while the other ports and the outer boundary of the computational domain are terminated by an absorbing boundary condition. GMRES is restarted every $200$ iterations, and the reported iteration counts are totals over all restart cycles.

\subsubsection{Multiscale board}\label{sec:res-pcb-ms}

\begin{figure}[pos=t]
\centering
\begin{minipage}[b]{0.45\linewidth}\centering
\includegraphics[width=\linewidth]{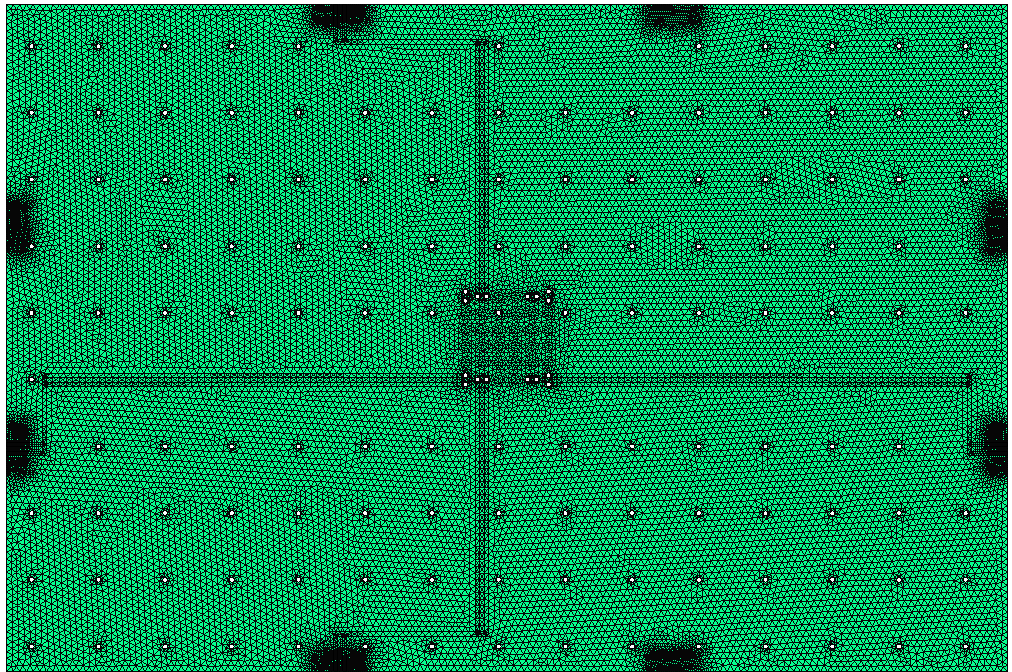}\\[-1pt]{\small (a)}
\end{minipage}\hfill
\begin{minipage}[b]{0.55\linewidth}\centering
\includegraphics[width=\linewidth]{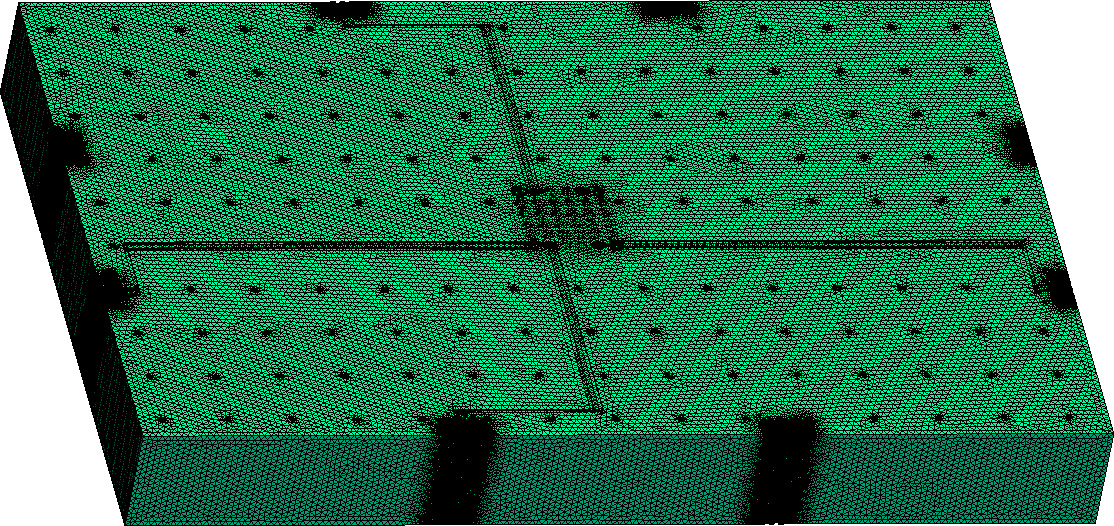}\\[-1pt]{\small (b)}
\end{minipage}\\[8pt]
\begin{minipage}[b]{0.42\linewidth}\centering
\includegraphics[width=\linewidth]{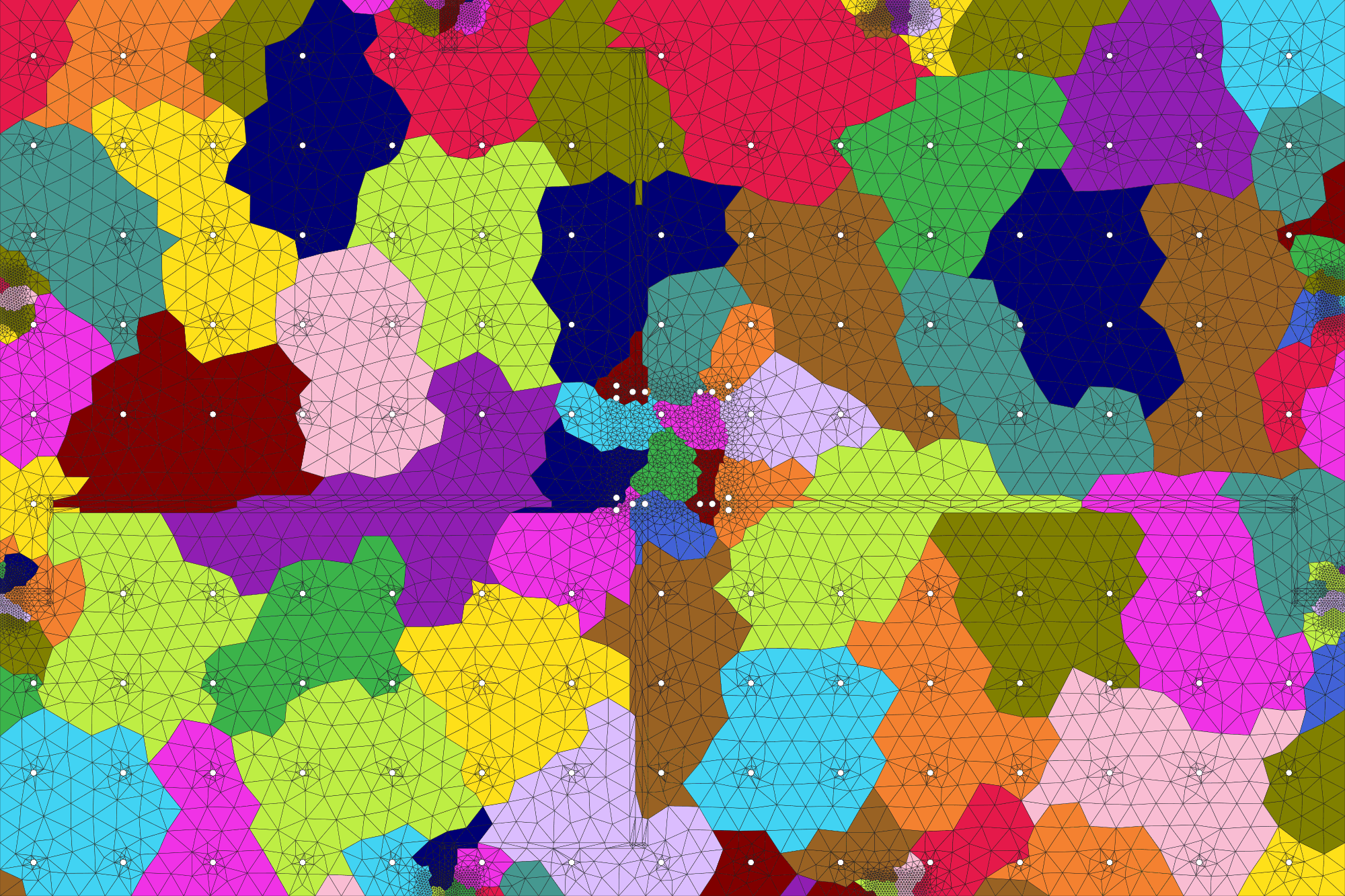}\\[-1pt]{\small (c)}
\end{minipage}\hfill
\begin{minipage}[b]{0.58\linewidth}\centering
\includegraphics[width=\linewidth]{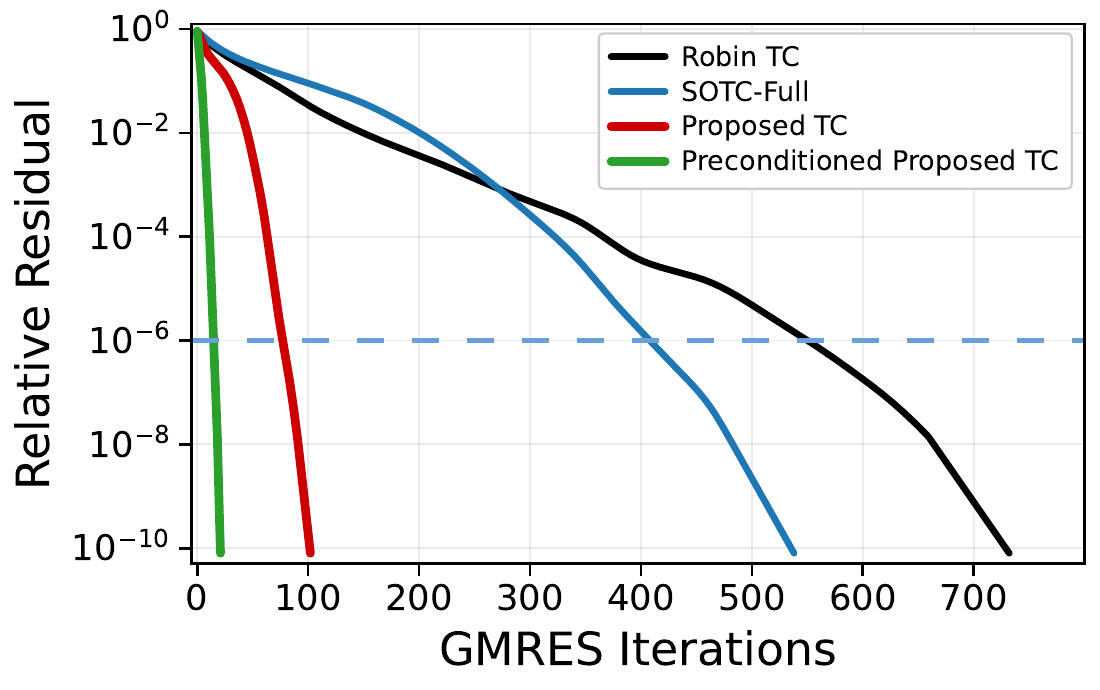}\\[-1pt]{\small (d)}
\end{minipage}
\caption{Multiscale printed circuit board: (a) top view and (b) oblique view of the board; (c) top view of the METIS partition into $300$ subdomains; (d) convergence histories of the global interface equation for the METIS partition into $200$ subdomains, with the $10^{-6}$ tolerance marked by the dashed line.}
\label{fig:mpcb}
\end{figure}

The first board measures $60\times40\times1.57$ mm, about $1.6\lambda_{0}\times1.1\lambda_{0}$ in the plane at $8.2$ GHz (Fig.~\ref{fig:mpcb}(a)). Eight pairs of closely spaced traces, four on each outer layer, run from $16$ ports at the edges of the board to a pad array at its center, and the two inner ground planes are stitched by an array of vias. The traces are $0.25$ mm wide with a center spacing of $0.55$ mm within each pair, and the four $18$ $\mu$m copper layers are separated by dielectric layers of $0.254$, $0.99$ and $0.254$ mm. Each pair ends in two signal vias of radius $0.15$ mm with pads of radius $0.2$ mm, which connect the outer layers through antipads of radius $0.45$ mm in the ground planes, beside a $6\times6$ array of pads of radius $0.27$ mm with a pitch of $1$ mm, from which the pads that would touch a signal via are omitted. The stitching vias have the same radius and lie on a $4$ mm grid, except near the traces. The board lies between two air layers of $6$ mm, so that the absorbing boundary condition acts on the faces of a $60\times40\times13.57$ mm box rather than directly on the outer-layer traces, where it would make the lines strongly lossy. The thin copper and dielectric layers and the details of the vias and ports give a mesh with edge lengths from $\lambda_{0}/2030$ in the copper layers to $\lambda_{0}/12$ in the air and about $2.8$ million unknowns. Since METIS balances the number of elements, the subdomains are smallest around the ports, the traces and the central pad array, where the mesh is finest, and the interfaces cut the board where the fine features excite strong evanescent fields (Fig.~\ref{fig:mpcb}(c)).

\begin{figure}[pos=t]
\centering
\includegraphics[width=0.85\linewidth]{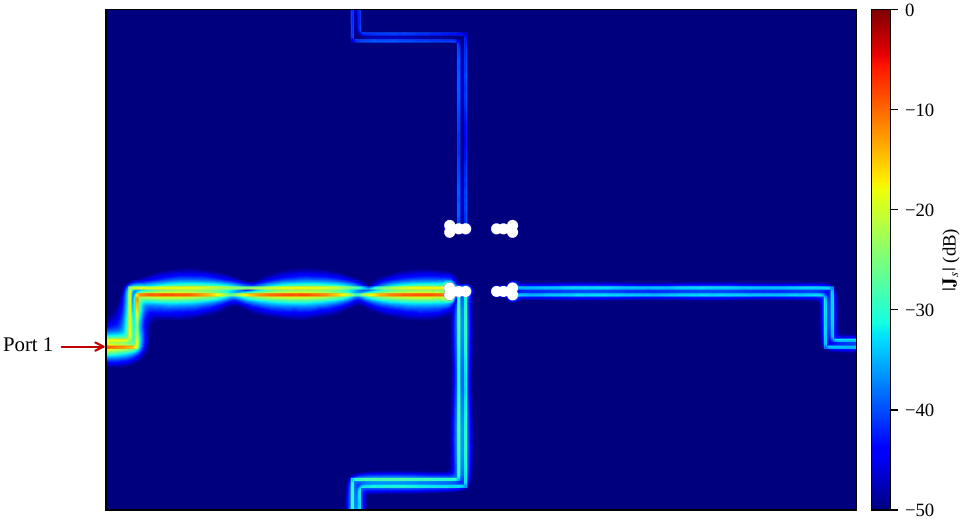}
\caption{Magnitude of the surface electric current density $|\mathbf{J}_{s}|$ on the multiscale board at $8.2$ GHz with port~$1$ driven, in dB relative to its maximum. The top-layer traces are shown over the upper ground plane. The white regions indicate the antipads around the signal vias; the central pads and stitching vias are omitted for clarity.}
\label{fig:mpcb_current}
\end{figure}

Figure~\ref{fig:mpcb_current} shows the surface current density when port~$1$, on the left edge of the board, is driven. The driven pair carries a standing wave with nulls about $10$ mm apart, half its guided wavelength~\cite{kirschning1984}, because its vias end in unconnected pads on the bottom layer and reflect most of the wave. Part of the wave couples through the vias into the other pairs, most strongly into the pair whose vias share antipads with those of the driven pair. The return current stays close to the traces~\cite{holloway1995}, so that over most of the board the current is more than $50$ dB below its maximum.

Figure~\ref{fig:mpcb}(d) shows the convergence histories for the METIS partition into $200$ subdomains. The Robin TC and SOTC-Full converge slowly, needing $550$ and $408$ iterations to reach $10^{-6}$ and $732$ and $538$ to reach $10^{-10}$. The proposed TC converges rapidly, in $77$ and $102$ iterations, about seven times fewer than the Robin TC, and the proposed preconditioned TC in $15$ and $21$, about $35$ times fewer. The same board serves for the robustness study of Section~\ref{sec:res-scaling}.

\subsubsection{Four-layer C-shaped board}\label{sec:res-pcb-cb}
\begin{figure}[pos=t]
\centering
\begin{minipage}[b]{0.22\linewidth}\centering
\includegraphics[width=\linewidth]{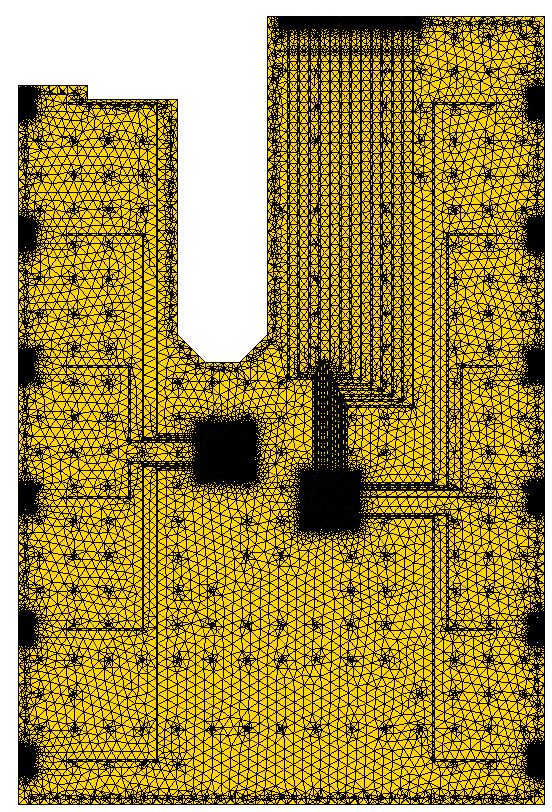}\\[-1pt]{\small (a)}
\end{minipage}\hfill
\begin{minipage}[b]{0.22\linewidth}\centering
\includegraphics[width=\linewidth]{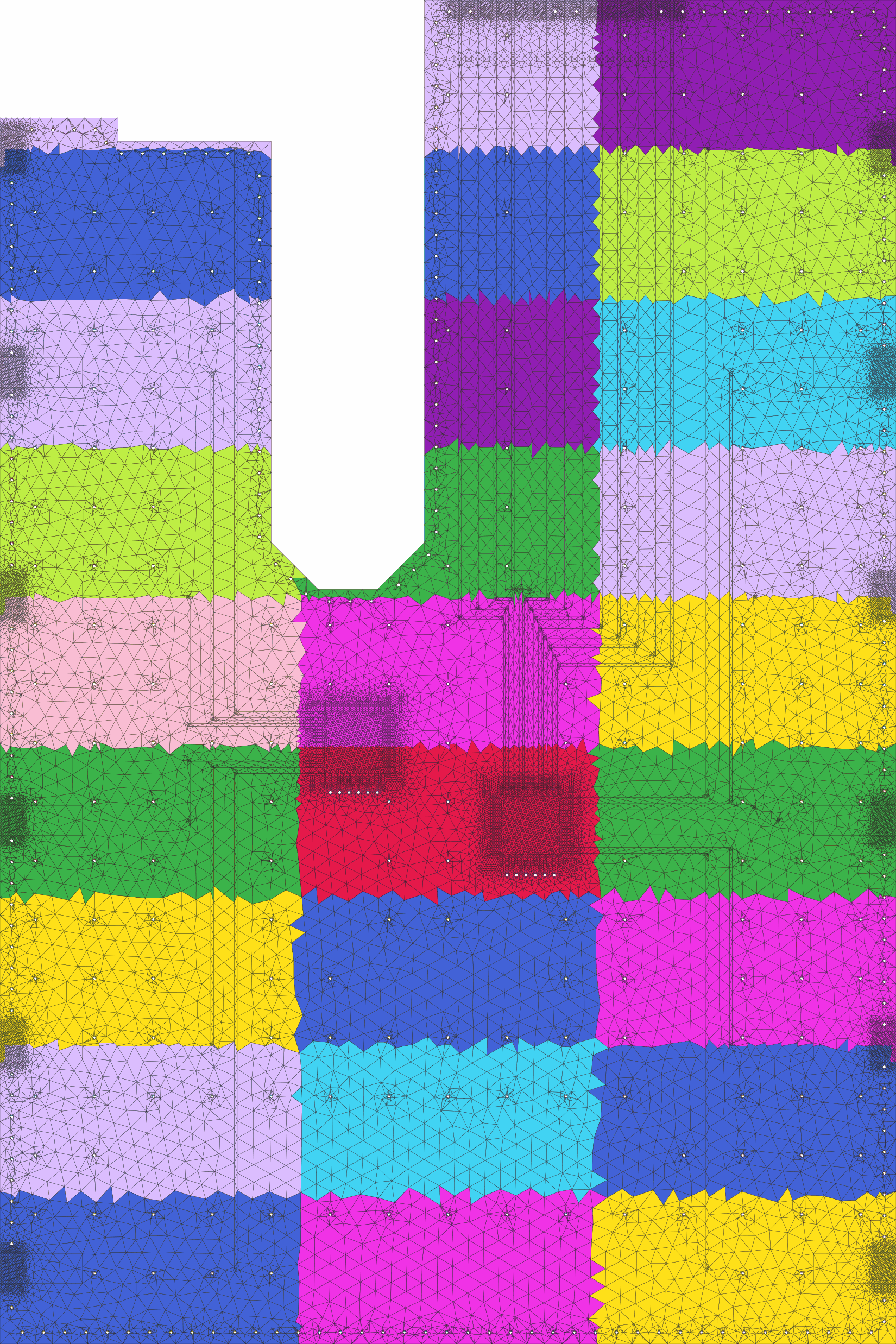}\\[-1pt]{\small (b)}
\end{minipage}\hfill
\begin{minipage}[b]{0.52\linewidth}\centering
\includegraphics[width=\linewidth]{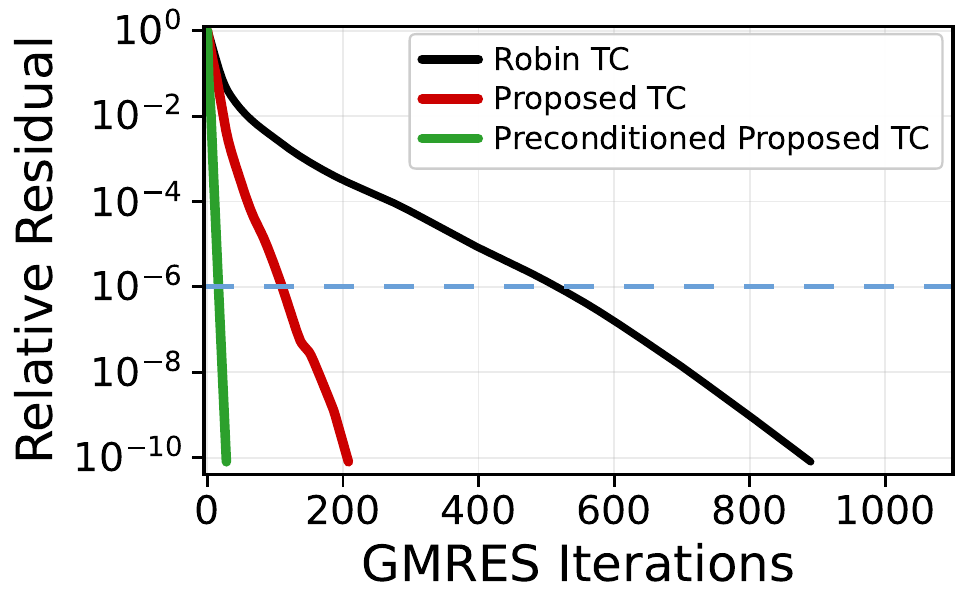}\\[-1pt]{\small (c)}
\end{minipage}
\caption{Four-layer C-shaped circuit board: (a) top view of the surface mesh; (b) top
layer of the partition into $81$ subdomains, $27$ blocks in the plane, each divided by
the two ground planes into three layers; (c) convergence histories of the global
interface equation, with the $10^{-6}$ tolerance marked by the dashed line.}
\label{fig:cboard}
\end{figure}

The second board, of $114\times76\times1.57$ mm or about $3.1\lambda_{0}\times2.1\lambda_{0}$ in the plane, follows the circuit board of \cite{lu2024precond,lu2024direct} (Fig.~\ref{fig:cboard}(a)). It has two outer signal layers with dense trace routing and pads, two inner ground planes and numerous vias, and $25$ ports along three of its edges, $13$ of them at a pitch of $1.5$ mm. The mesh has edge lengths from $\lambda_{0}/460$ to $\lambda_{0}/12$ and about $4.5$ million unknowns. The board is decomposed along its ground planes, the natural choice for multilayer boards \cite{lu2024precond}, into $81$ subdomains, $27$ blocks in the plane, each divided into three layers (Fig.~\ref{fig:cboard}(b)).

Boards of this kind are known to be demanding. In \cite{lu2024direct}, this board is described as a particularly challenging case for iterative DDMs, and this difficulty motivated the use of a direct DDM solver. Our\ runs confirm this difficulty. As Fig.~\ref{fig:cboard}(c) shows, the Robin TC needs $516$ iterations to reach $10^{-6}$ and close to a thousand, $890$, to reach $10^{-10}$. The proposed TC converges rapidly, in $111$ and $208$ iterations, four to five times fewer, and the proposed preconditioned TC in $17$ and $28$, about thirty times fewer.

\subsection{Photonic bandgap structure}\label{sec:res-pbg}

\begin{figure}[pos=t]
\centering
\begin{minipage}[b]{0.505\linewidth}\centering
\includegraphics[width=\linewidth]{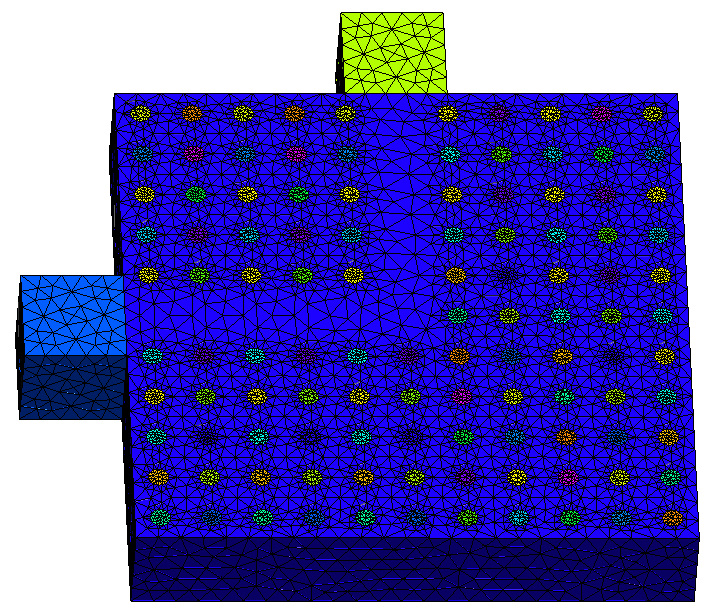}\\[-1pt]{\small (a)}
\end{minipage}\hfill
\begin{minipage}[b]{0.435\linewidth}\centering
\includegraphics[width=\linewidth]{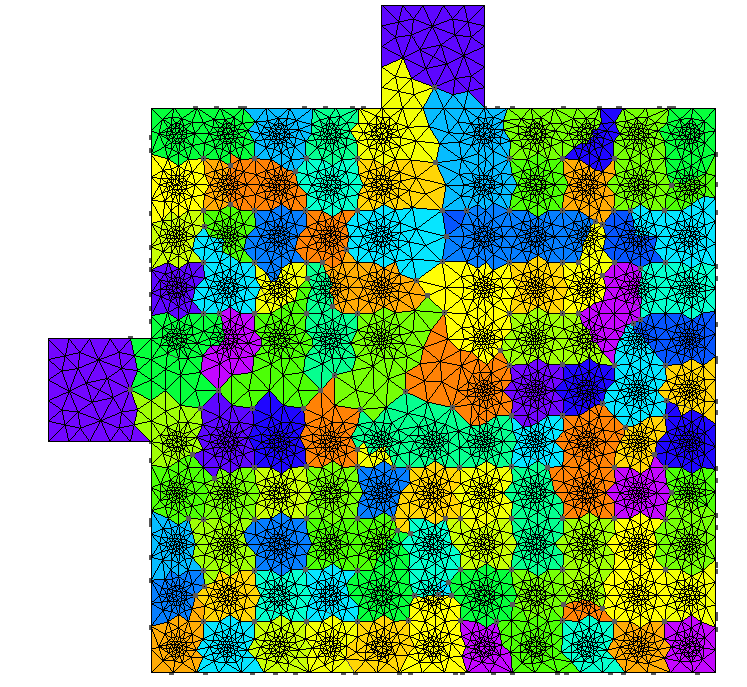}\\[-1pt]{\small (b)}
\end{minipage}\\[10pt]
\begin{minipage}[b]{0.82\linewidth}\centering
\includegraphics[width=\linewidth]{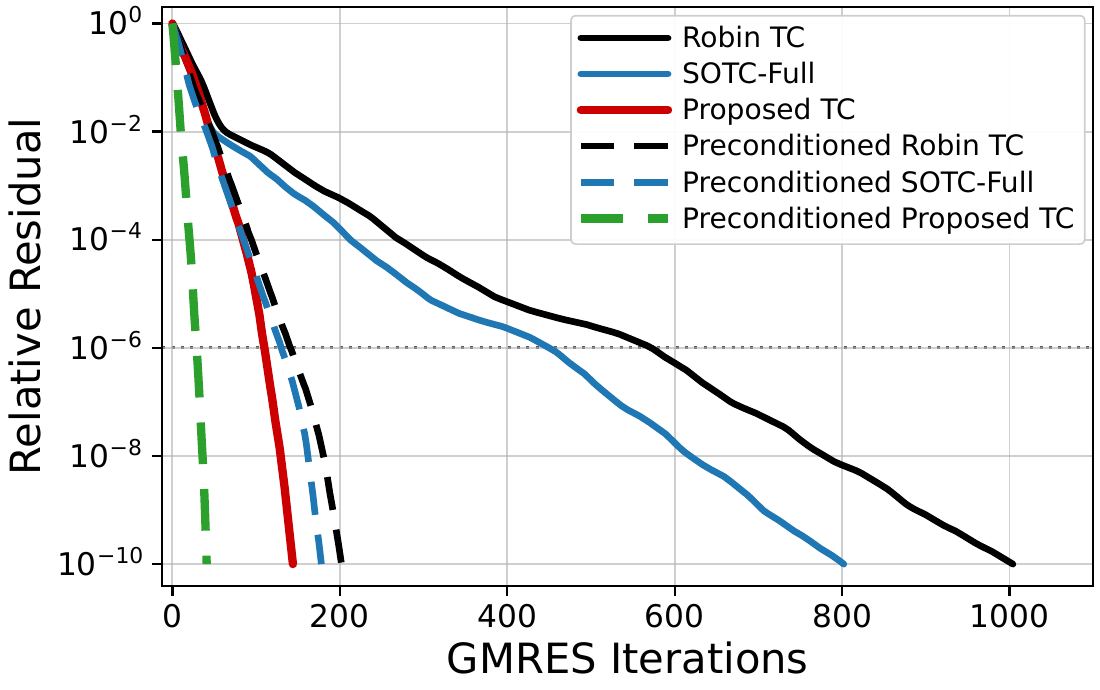}\\[-1pt]{\small (c)}
\end{minipage}
\caption{Photonic bandgap structure: (a) geometry with the feed stubs; (b) METIS partition, illustrated on a coarse mesh; (c) convergence histories of the global interface equation on the discretization with about $30$ million unknowns, without (solid) and with (dashed) the preconditioner, with the $10^{-6}$ tolerance marked by the dotted line.}
\label{fig:pbg}
\end{figure}

\begin{figure}[pos=t]
\centering
\begin{minipage}[t]{0.49\linewidth}\centering
\includegraphics[width=\linewidth]{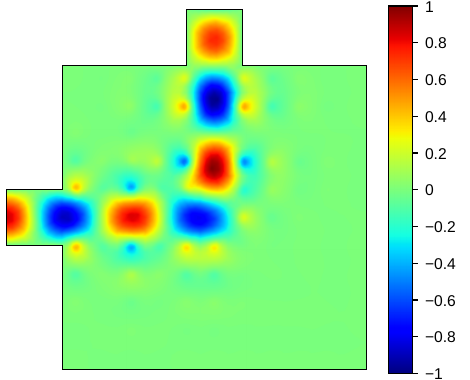}\\[-1pt]{\small (a)}
\end{minipage}\hfill
\begin{minipage}[t]{0.49\linewidth}\centering
\includegraphics[width=\linewidth]{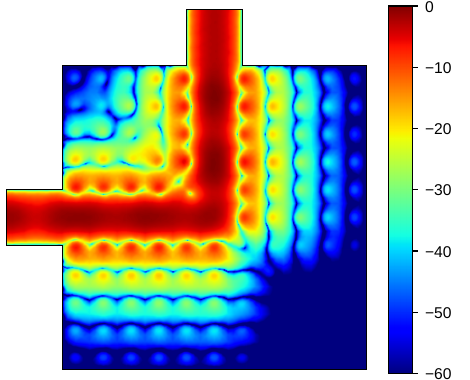}\\[-1pt]{\small (b)}
\end{minipage}
\caption{Photonic bandgap structure at $14.0$ GHz, top view of the electric field along the rods in the mid-plane between the PEC plates, computed with the proposed TC: (a) real part, normalized to its maximum magnitude; (b) magnitude in dB relative to its maximum.}
\label{fig:pbg-field}
\end{figure}

Photonic bandgap (PBG) structures are periodic lattices of dielectric or metallic elements whose band gaps forbid propagation in a range of frequencies, so that waves are confined to defects in the lattice. Their repeated cells make them natural candidates for DDMs~\cite{li2007}, and they have long served as DDM benchmarks~\cite{vouvakis2006,li2006,xue2012nonconformal}. The PBG structure considered here (Fig.~\ref{fig:pbg}(a)) is an $11\times11$ square lattice of dielectric rods (lattice constant $a=7.5$ mm, rod radius $0.2a=1.5$ mm, $\varepsilon_{r}=11.56$) in air between two PEC plates separated by $a$. A single-row line defect turns through a sharp $90^{\circ}$ bend and is fed by rectangular stubs of side $2a$ at both ends. The structure follows the waveguide bend of \cite{li2006}, and the PEC plates, as in \cite{xue2012nonconformal}, make the problem two-dimensional for the polarization with the electric field along the rods. The band gap extends from $11.42$ to $16.82$ GHz, and the structure is simulated at $14.0$ GHz, near the center of the gap, where the crystal attenuates the field by about $11$ dB per rod row and the bend transmits about $98\%$ of the incident power, as expected for sharp bends in photonic crystal waveguides~\cite{mekis1996}. The field computed with the proposed TC is confined to the line defect and follows it around the bend (Fig.~\ref{fig:pbg-field}(a)).

The PBG structure is demanding for iterative DDMs. The high-contrast rods, whose radius is a fifth of the lattice constant and inside which the wavelength is $3.4$ times shorter than in air, require a finer mesh than the air between them, and the lattice repeats this detail over many cells, so that the discretization is multiscale. Within the band gap the field is purely evanescent away from the defect (Fig.~\ref{fig:pbg-field}(b)), and since the structure is only $a$ thick, about a third of a free-space wavelength, the subdomains of any partition span small fractions of a wavelength and their interfaces carry strong, deep-evanescent content.

The structure was discretized with about $30$ million unknowns and partitioned by METIS (Fig.~\ref{fig:pbg}(b)). All conditions converge to the same solution. The Robin TC needs $1004$ iterations to reach $10^{-10}$ and SOTC-Full $802$, whereas the proposed TC converges rapidly, in $144$ iterations, about seven times fewer than the Robin TC (Fig.~\ref{fig:pbg}(c)). The double-sweep preconditioner accelerates all three conditions, to $197$ iterations for the Robin TC, $151$ for SOTC-Full and $41$ for the proposed TC. The proposed TC alone thus converges faster than the preconditioned conventional conditions, and with the preconditioner it needs $24$ times fewer iterations than the Robin TC and five times fewer than the preconditioned Robin TC and SOTC-Full.

\subsection{Vivaldi antenna array with radome}\label{sec:res-vivaldi}

\begin{figure}[pos=!tp]
\centering
\begin{minipage}[b]{0.52\linewidth}\centering
\includegraphics[width=\linewidth]{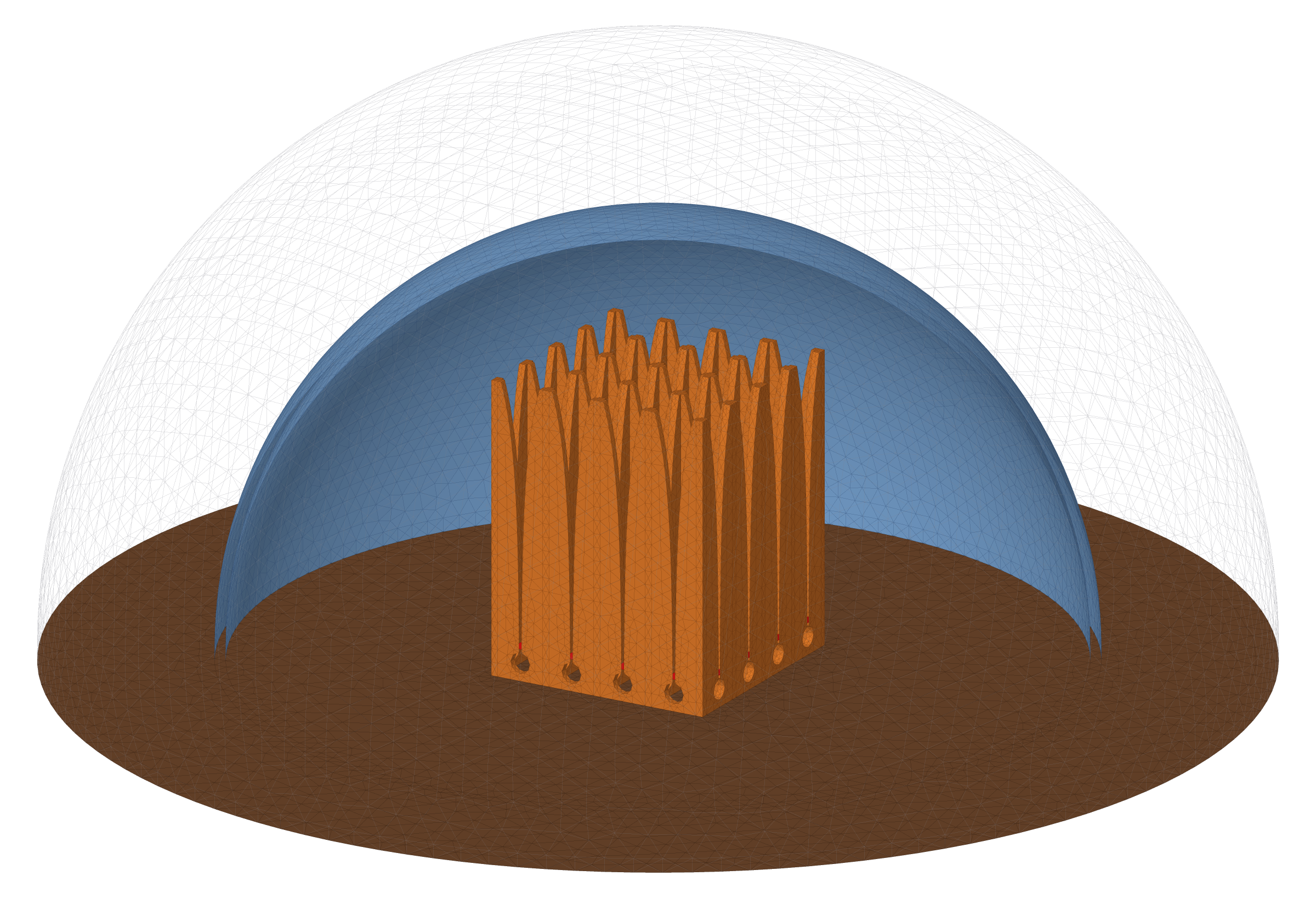}\\[-1pt]{\small (a)}
\end{minipage}\\[6pt]
\begin{minipage}[b]{0.49\linewidth}\centering
\includegraphics[width=\linewidth]{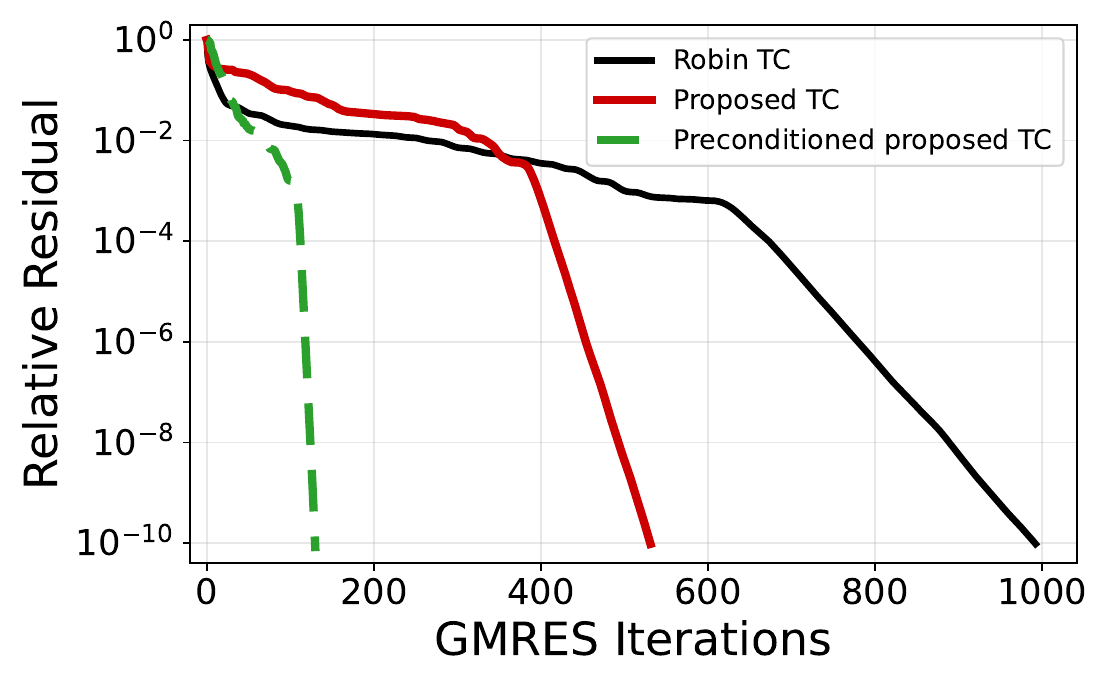}\\[-1pt]{\small (b)}
\end{minipage}\hfill
\begin{minipage}[b]{0.49\linewidth}\centering
\includegraphics[width=\linewidth]{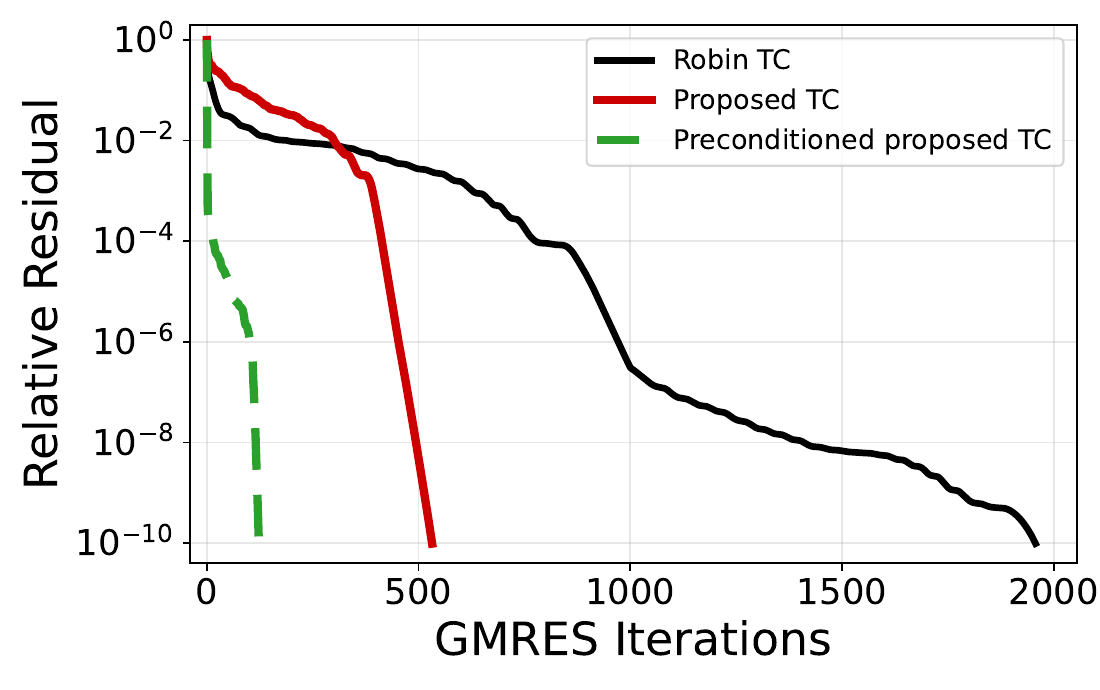}\\[-1pt]{\small (c)}
\end{minipage}\\[6pt]
\begin{minipage}[b]{0.49\linewidth}\centering
\includegraphics[width=\linewidth]{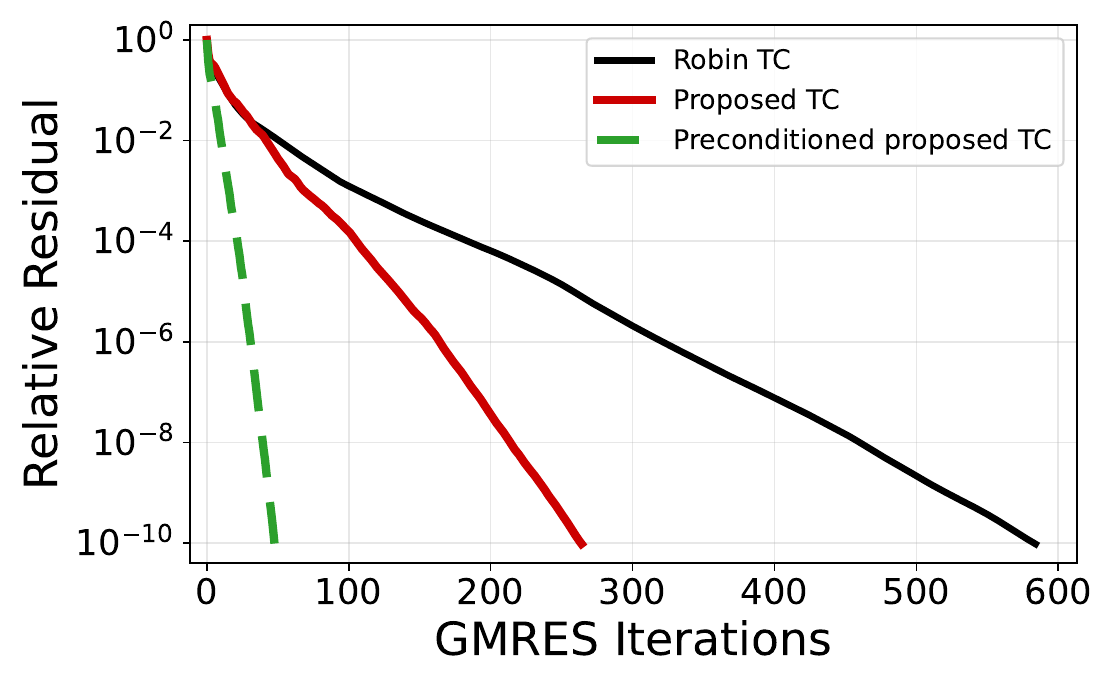}\\[-1pt]{\small (d)}
\end{minipage}\hfill
\begin{minipage}[b]{0.49\linewidth}\centering
\includegraphics[width=\linewidth]{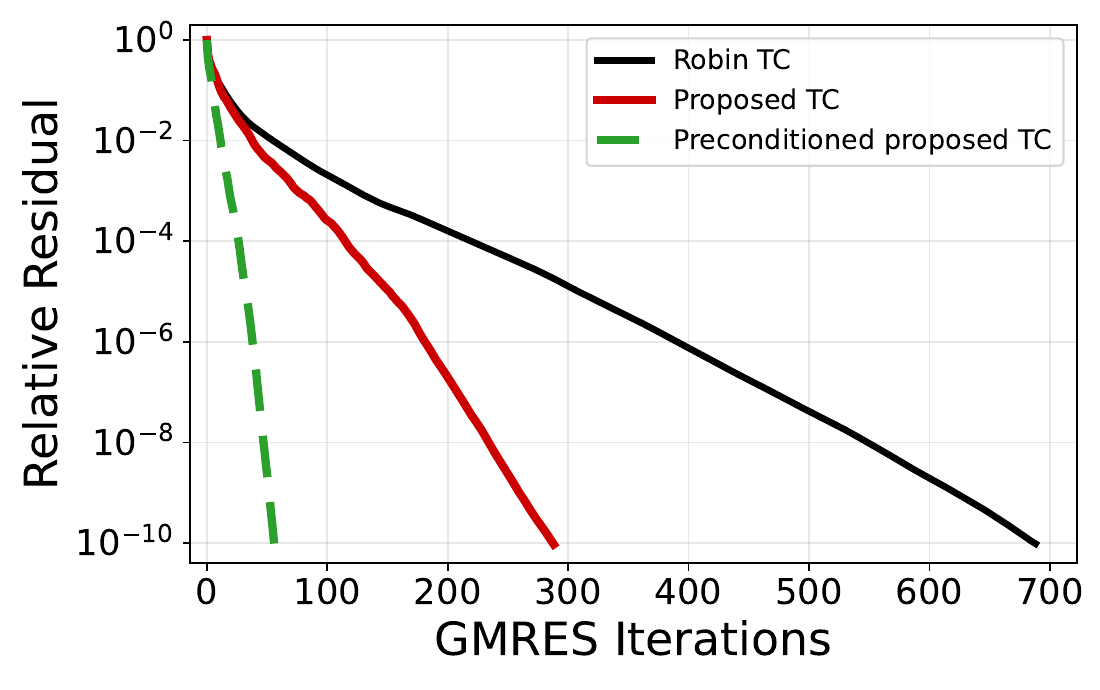}\\[-1pt]{\small (e)}
\end{minipage}
\caption{Vivaldi antenna array with radome: (a) cutaway view of the array, the radome with its near half removed, and the absorbing boundary, with the surface mesh; convergence histories of the global interface equation for the METIS partitions into (b) $70$ and (c) $200$ subdomains at $2.5$ GHz, and into (d) $70$ and (e) $200$ subdomains at $10$ GHz.}
\label{fig:vivaldi}
\end{figure}

The last example is a dual-polarized Vivaldi antenna array under a dielectric radome (Fig.~\ref{fig:vivaldi}(a)), similar to the radome-enclosed array of \cite{paraschos2012}. Orthogonal metal fins in an egg-crate arrangement on a PEC ground plane form $4\times4$ cells with $40$ exponentially tapered slot elements, $20$ for each polarization. The slots are spaced $8$ mm apart, the fins are $42.5$ mm high, and each element is fed by a port across its slot near the ground plane, with the $20$ elements of one polarization excited. A hemispherical radome with relative permittivity $\varepsilon_{r}=2.6$, radius $60$ mm, and thickness $1.5$ mm covers the array, and a hemispherical absorbing boundary of radius $84$ mm truncates the domain. The array is wideband and is analyzed at $2.5$ and $10$ GHz on the same mesh with about $7.65$ million unknowns.

Unlike the previous examples, in which the fields are guided or confined by the structure, the array radiates into open space through the radome. Radiation plays a much larger role here than in the previous examples, and arrays of this kind are common test cases for DDMs with Robin-type TCs \cite{lee2005,vouvakis2011,xue2011,paraschos2012}. Even here, however, the interfaces carry evanescent content. The fins form cells only $8$ mm wide, about a fifteenth of the free-space wavelength at $2.5$ GHz and a quarter at $10$ GHz, the slots narrow to about $0.4$ mm at the feeds, and the reactive near field of the elements fills the region around the array. Since METIS balances the number of elements and the mesh is finest around the slots, most subdomains cluster in this region, and the interfaces cut the elements as well as the air and the radome. The geometry is thus multiscale, from the $0.4$ mm slots and the $1.5$ mm radome wall to a computational domain $1.4$ wavelengths in diameter at $2.5$ GHz and $5.6$ wavelengths at $10$ GHz. The mesh was partitioned by METIS into $70$ and $200$ subdomains.

\begin{figure}[pos=!tp]
\centering
\begin{minipage}[t]{0.62\textwidth}\centering
\includegraphics[width=\linewidth]{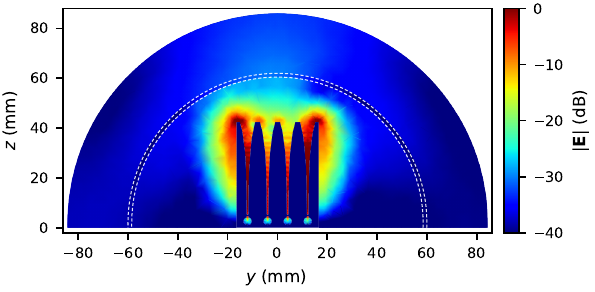}\\[-1pt]{\small (a)}
\end{minipage}\\[6pt]
\begin{minipage}[t]{0.42\textwidth}\centering
\includegraphics[width=\linewidth]{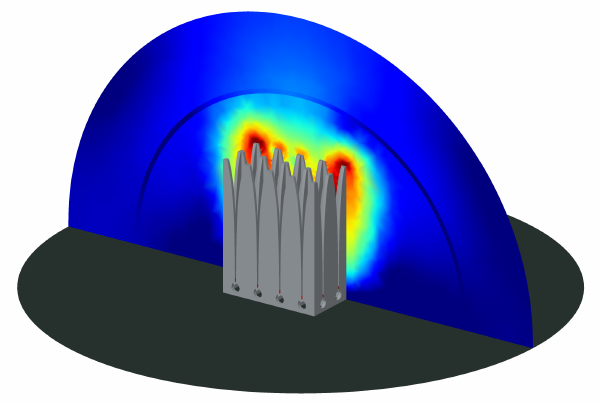}\\[-1pt]{\small (b)}
\end{minipage}\hfill
\begin{minipage}[t]{0.56\textwidth}\centering
\includegraphics[width=\linewidth]{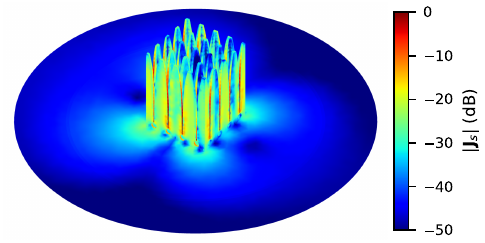}\\[-1pt]{\small (c)}
\end{minipage}
\caption{Electric field magnitude distribution around of the Vivaldi antenna array with radome, computed with the proposed TC on $200$ subdomains: (a) $|\mathbf{E}|$ on the plane $x=0$ in dB, normalized to its level at the mouths of the flares, with the radome wall between the dashed lines; (b) isometric view of the same plane with the array and the ground plane, on the color scale of (a); (c) magnitude of the surface current $\mathbf{J}_{s}=\hat{\mathbf{n}}\times\mathbf{H}$ induced on the metal surfaces, in dB.}
\label{fig:vivaldi-field}
\end{figure}

Fig.~\ref{fig:vivaldi-field} shows the electric field intensity computed with the proposed TC at $2.5$ GHz using $200$ subdomains. Figs.~\ref{fig:vivaldi-field}(a) and (b) show the field on the $x=0$ plane, which passes through the central fin and four excited slots. The field is strongest inside the slots and near their flared openings, and its magnitude decreases by approximately $30$ dB toward the radome. The radome wall is visible as a thin region of weaker field. At the inner surface of the radome, the normal component of the electric field decreases in the dielectric, while the tangential component remains continuous. Outside the radome, the radiated field extends toward the absorbing boundary. The induced surface currents, shown in Fig.~\ref{fig:vivaldi-field}(c), are concentrated along the slot edges and outer flares and also spread across the ground plane.

At $2.5$ GHz, the Robin TC requires $992$ and $1957$ iterations to reach $10^{-10}$ for $70$ and $200$ subdomains, respectively, whereas the proposed TC converges in $531$ and $532$ iterations, and the proposed preconditioned TC in only $130$ and $123$ (Fig.~\ref{fig:vivaldi}(b),(c)). Thus, while the Robin iteration count nearly doubles as the number of subdomains increases, the proposed TC and its preconditioned version maintain almost the same iteration counts. This demonstrates rapid convergence and robustness with respect to the number of subdomains, even for this large-scale radiation problem. At $10$ GHz, the Robin TC converges faster because propagating interface modes become more dominant. Nevertheless, the proposed TC maintains its advantage. For $70$ and $200$ subdomains, the Robin TC requires $584$ and $688$ iterations, compared with $264$ and $288$ for the proposed TC and only $48$ and $56$ for the proposed preconditioned TC (Fig.~\ref{fig:vivaldi}(d),(e)).

\subsection{Interface field and flux continuity}\label{sec:res-continuity}

One of the principal advantages of the \fetifour formulation, and one of the main drivers of the convergence acceleration observed in the preceding examples, is the improved continuity across the interfaces. At an interface between two subdomains, Maxwell's equations require the continuity of the tangential field intensities and of the normal flux densities. The Robin TC and SOTC-Full act on the tangential traces only, through a single impedance relation that does not enforce the normal fluxes directly. The two channels of the proposed TC pair each tangential field with a normal flux and thus impose the continuity of the tangential fields and of the normal flux densities directly, without introducing separate auxiliary surface-current or surface-charge unknowns. The mixed $\E$-$\B$ discretization makes this direct enforcement possible, since it carries the normal flux density on every interface face as an unknown of its own.

\begin{table}[t]
\caption{Interface jump statistics over all interface degrees of freedom at the $10^{-6}$ stopping tolerance, for the METIS partitions of the WR-90 waveguide into $64$ subdomains and of the X-band filter into $150$ subdomains.}
\label{tab:jumps}
\begin{tabular*}{\tblwidth}{@{}LLCCCC@{}}
\toprule
& & \multicolumn{2}{c}{$|\Delta(\nv\times\E)|$} & \multicolumn{2}{c}{$|\Delta(\nv\cdot\B)|$}\\
\cmidrule(lr){3-4}\cmidrule(lr){5-6}
Example & Transmission condition & mean & max & mean & max\\
\midrule
WR-90 waveguide & Robin TC & $3.3\times10^{-9}$ & $1.4\times10^{-8}$ & $7.7\times10^{-9}$ & $9.1\times10^{-7}$\\
 & SOTC-Full & $1.2\times10^{-9}$ & $1.2\times10^{-8}$ & $3.4\times10^{-9}$ & $8.3\times10^{-7}$\\
 & Proposed TC & $1.4\times10^{-11}$ & $1.2\times10^{-10}$ & $1.2\times10^{-13}$ & $2.2\times10^{-12}$\\
\midrule
X-band filter & Robin TC & $3.5\times10^{-9}$ & $1.4\times10^{-7}$ & $9.2\times10^{-8}$ & $2.1\times10^{-5}$\\
 & SOTC-Full & $1.2\times10^{-9}$ & $1.8\times10^{-7}$ & $4.4\times10^{-8}$ & $5.1\times10^{-5}$\\
 & Proposed TC & $1.8\times10^{-11}$ & $2.2\times10^{-10}$ & $1.7\times10^{-14}$ & $1.2\times10^{-12}$\\
\bottomrule
\end{tabular*}
\end{table}

To quantify this continuity, the jumps $|\Delta(\nv\times\E)|$ and $|\Delta(\nv\cdot\B)|$ between the traces of neighboring subdomains were measured over all interface degrees of freedom. At the $10^{-6}$ tolerance (Table~\ref{tab:jumps}), the proposed TC lowers the worst-case normal-flux jump by nearly six orders of magnitude on the METIS-partitioned WR-90 guide and by more than seven on the X-band filter partitioned into $150$ subdomains, and the tangential-field jumps by two to three orders of magnitude. SOTC-Full, whose additional terms also act on the tangential traces only, stays at the level of the Robin TC. The largest jumps of the Robin TC, and the largest gain of the proposed TC, occur on the challenging multiscale geometries given in this paper, whose interfaces meet along numerous corner edges.

The difference matters most when the iteration is stopped early. With the conventional TCs, the interface iteration on large multiscale problems is in practice stopped at a relaxed tolerance, typically a relative residual of $10^{-3}$ to $10^{-4}$~\cite{xue2012nonconformal,lu2024direct}, since tighter tolerances would take thousands of iterations, and the accuracy of the solution at that point is then set by the TC. At $10^{-3}$, the interface jumps of the Robin TC and SOTC-Full visibly degrade the solution. The proposed TC imposes both continuity conditions of Maxwell's equations directly and transmits a consistent flux to both sides from the first iteration, so that at $10^{-3}$ it already yields a solution close to the converged one~\cite{sik2026awpl}, and it reaches $10^{-10}$ in a fraction of the iterations of the conventional conditions. The restored continuity thus accelerates the iteration and preserves the accuracy of the solution when the iteration is stopped at a relaxed tolerance.

\subsection{Scalability with respect to the number of subdomains}\label{sec:res-scaling}
 
\subsubsection{Iteration count analysis}\label{sec:res-gamma}
 
Across the numerical experiments, the Robin TC generally requires substantially more iterations as the number of subdomains increases, while SOTC-Full exhibits somewhat slower growth. In contrast, the proposed TC is considerably less sensitive to the number of subdomains. In addition, the proposed preconditioner maintains low iteration counts with only modest growth with the number of subdomains. This behavior is observed in the waveguide and filter examples (Tables~\ref{tab:wg-metis} and \ref{tab:filter}) as well as in the Vivaldi antenna array (Section~\ref{sec:res-vivaldi}). Since this growth governs the scalability of the method (Section~\ref{sec:cost}), it was measured systematically on the multiscale board considered in Section~\ref{sec:res-pcb}, partitioned by METIS into $50$, $100$, $200$, $300$ and $400$ subdomains (Table~\ref{tab:nd}). A least-squares fit $N_{\mathrm{it}}\propto N_{s}^{\gamma}$ gives $\gamma=0.88$ for the Robin TC and $\gamma=0.75$ for SOTC-Full. The proposed TC on the other hand has $\gamma=0.35$ before preconditioning $\gamma=0.19$ after preconditioning. The iteration count grows modestly from $11$ to $16$ while the number of subdomains grows eightfold. The ratio between the Robin and the proposed preconditioned counts grows accordingly, from $14$ at $50$ subdomains to $62$ at $400$ subdomains. The exponent $\gamma$ measures the scalability of the iteration with respect to the number of subdomains indicating that the partition can be refined with little penalty on the number of iterations.

\begin{table}[t]
\caption{GMRES iterations to $10^{-6}$ for the METIS partitions of the multiscale printed
circuit board at $8.2$ GHz, and exponent $\gamma$ of the fit
$N_{\mathrm{it}}\propto N_{s}^{\gamma}$.}
\label{tab:nd}
\begin{tabular*}{\tblwidth}{@{}CCCCC@{}}
\toprule
$N_{s}$ & Robin TC & SOTC-Full & Proposed TC & Proposed preconditioned TC\\
\midrule
50 & 154 & 125 & 44 & 11\\
100 & 337 & 254 & 58 & 12\\
200 & 550 & 408 & 77 & 15\\
300 & 792 & 514 & 84 & 15\\
400 & 995 & 617 & 91 & 16\\
\midrule
$\gamma$ & 0.88 & 0.75 & 0.35 & 0.19\\
\bottomrule
\end{tabular*}
\end{table}

\subsubsection{Optimal number of subdomains}\label{sec:res-nsopt}

Section~\ref{sec:cost} derived the optimal number of subdomains \eqref{eq:Nsopt} for compact subdomains and direct solves at both levels. In FETI-DP the interface equation is solved iteratively, and the second term of \eqref{eq:cost} becomes the iteration cost, $N_{\mathrm{it}}\propto N_{s}^{\gamma}$ applications of the interface operator (Section~\ref{sec:res-gamma}) and their orthogonalization. One application takes $O(\sum_{m}n_{m}^{2})$ operations (Section~\ref{sec:precond}), that is, $O(N_{\lambda}^{2}/N_{s})$ for $O(N_{s})$ interfaces of $O(N_{\lambda}/N_{s})$ multipliers each, and the orthogonalization takes $O(N_{\mathrm{it}}^{2}N_{\lambda})$ operations in all. With $N_{\lambda}\propto N^{2/3}N_{s}^{1/3}$ the cost becomes
\begin{equation}
C(N_{s})=c_{1}\frac{N^{2}}{N_{s}}+c_{3}N_{s}^{\gamma}\frac{N_{\lambda}^{2}}{N_{s}}+c_{4}N_{s}^{2\gamma}N_{\lambda}=c_{1}\frac{N^{2}}{N_{s}}+c_{3}N^{4/3}N_{s}^{\gamma-1/3}+c_{4}N^{2/3}N_{s}^{2\gamma+1/3},
\label{eq:cost-iter}
\end{equation}
and $dC/dN_{s}=0$, a quadratic equation in $N_{s}^{\gamma+2/3}/N^{2/3}$, gives
\begin{equation}
N_{s}^{\ast}\propto N^{2/(3\gamma+2)}.
\label{eq:Nsopt-iter}
\end{equation}
For the proposed preconditioned TC (with $\gamma=0.19$), it grows as $N^{0.78}$, for the proposed TC as $N^{0.66}$ and for the Robin TC ( with $\gamma=0.88$), as $N^{0.43}$. This is unlike the constant optimum of \eqref{eq:Nsopt}, because an iteration is far cheaper than a direct solve. A smaller exponent $\gamma$ thus lets the partition follow the growth of the problem more closely and lowers the growth of the solution time with the problem size.

Table~\ref{tab:nd-time} indicates this trade-off, measured for the multiscale board example of Table~\ref{tab:nd} with all four conditions. With larger number of subdomains, the factorizations shrink, but the global interface equation grows and takes more iterations. The point where the balance lies depends on the TC. With the $\gamma$ of Table~\ref{tab:nd}, the interface growth of $N_{s}^{0.58}$ for this thin board (which the partition cuts into columns), and the three constants of \eqref{eq:cost-iter} fitted to the measured times, the model places the optimum at about $90$, $110$, $190$ and $430$ subdomains for the Robin TC, SOTC-Full, the proposed TC, and the proposed preconditioned TC, against the measured $100$, $100$, $200$ and $300$, in the respective order. The first three are close for an asymptotic estimate. For the proposed preconditioned TC, whose time changes by only $2$ min from $300$ to $400$ subdomains, the model places this flat optimum beyond the measured one.

From $100$ to $400$ subdomains the time of the Robin TC grows by a factor of $7.3$, since every refinement of the partition beyond its optimum is paid for with more iterations. Conversely, the proposed preconditioned TC falls to $13$ min at $300$ subdomains, less than a third of the shortest Robin TC time. A TC whose iteration count is nearly independent of the number of subdomains is highly desirable because the partition can be suitably refined, as Section~\ref{sec:cost} anticipates, with subdomain problems become smaller and their direct factorizations cheaper. Beyond the reduced iteration counts and the robustness of the preceding sections, this weak dependence of the iteration count on the number of subdomains is what makes the iterative DDM highly scalable.

\begin{table}[t]
\caption{Solution time in minutes to the $10^{-10}$ tolerance for the METIS partitions of the multiscale printed circuit board of Table~\ref{tab:nd}, and the number of subdomains with the shortest time, measured and predicted by \eqref{eq:cost-iter}.}
\label{tab:nd-time}
\begin{tabular*}{\tblwidth}{@{}CCCCC@{}}
\toprule
$N_{s}$ & Robin TC & SOTC-Full & Proposed TC & Proposed preconditioned TC\\
\midrule
100 & 41 & 38 & 33 & 31\\
200 & 88 & 58 & 27 & 18\\
300 & 155 & 102 & 29 & 13\\
400 & 299 & 175 & 37 & 15\\
\midrule
$N_{s}^{\ast}$, measured & 100 & 100 & 200 & 300\\
$N_{s}^{\ast}$, model & 90 & 110 & 190 & 430\\
\bottomrule
\end{tabular*}
\end{table}

\subsection{Accuracy and solution time}\label{sec:res-accuracy}

When the iteration is run to the $10^{-10}$ tolerance, the three conditions converge to nearly the same electric field in the numerical examples. For the uniformly partitioned WR-90 waveguide, the relative $L^{2}$-norm difference between the proposed and the Robin TC-based computed electric fields is $1.1\times10^{-7}$, and it stays below $10^{-6}$ in the other examples. Additionally, the preconditioned solutions agree well with the unpreconditioned ones. In the examples with an analytical or semi-analytical reference, the error of all three conditions with respect to that reference is determined by the finite-element discretization error rather than by the transmission condition. The WR-90 results agree with the analytical TE$_{10}$ field to $99.5\%$ in the relative $L^{2}$-norm, and the other waveguide references are reproduced to better than $99\%$.

The total solution time consists of the setup time, which factorizes the subdomains and forms the interface data, and of the iterations, each costing one back-substitution per subdomain, one corner solve, and the orthogonalization. The face unknowns make the setup of the two-channel TC nearly two times longer than that of the wave equation-based FETI-DP approaches in all runs. In addition, one single iteration of the former is costlier than an iteration of the latter because of the larger factorizations and of the four multipliers (instead of two) per interface. However, the reduction of the iteration count more than compensates for the single iteration cost. For the uniformly partitioned WR-90 guide, the proposed TC reaches $10^{-10}$ in $68$ iterations against $301$ for the Robin TC. The compute time falls from $380.7$ s to $189.3$ s, a factor of two. For the X-band filter of Section~\ref{sec:res-filter} partitioned into $200$ subdomains, the Robin TC, SOTC-Full and the proposed TC need $1318$, $692$ and $184$ iterations, and the total time falls from $412$ min with the Robin TC and $251$ min with SOTC-Full to $128$ min with the proposed TC. The reduction in compute time is more pronounced for larger and multiscale problems. On the printed circuit board partitioned into $200$ subdomains, the compute time decreases from $5280$ s with the Robin TC and $3480$ s with SOTC-Full to $1605$ s with the proposed TC. Across all numerical experiments considered, the proposed two-channel TC consistently accelerates the convergence of the FETI-DP iterative solver compared with conventional transmission conditions, and these improvements translate into substantially shorter compute times.

The preconditioner widens this gap further. On the multiscale board problem with $200$ subdomains, the proposed preconditioned TC reduces the iteration count to $21$ iterations from $732$ for the unpreconditioned Robin TC, for reaching a $10^{-10}$ residual. 
On the filter problem with $150$ subdomains, the iteration count is reduced from $965$ to $11$ and in the L-shaped waveguide problem with $220$ subdomains, from $1096$ to only $9$. Each preconditioned iteration adds two sweeps over the interface blocks to the back-substitution per subdomain, and the setup of the preconditioner adds the factorization of these blocks, both without additional subdomain solves (Section~\ref{sec:precond}). On the filter partitioned into $150$ subdomains, the total time falls from $465$ min with the Robin TC to $65$ min with the proposed preconditioned TC. With about ten to twenty iterations, the interface iteration takes only a small fraction of the overall solution time.

\section{Conclusions and outlook}\label{sec:conclusions}

In this paper, a rapidly convergent iterative DDM for Maxwell's equations, robust with respect to the number of subdomains, has been developed. This method is built on a new two-channel TC, constructed from the Faraday and Amp\`ere-Maxwell equations in a mixed $\E$-$\B$ finite-element setting with Whitney edge and face elements. Each channel pairs a tangential field with a normal flux, and the two-sided enforcement of both channels through four Lagrange multipliers per interface defines the \fetifour method, which keeps the primal corner edges of FETI-DP. The continuity of the tangential fields and of the normal fluxes is thereby enforced directly on every DDM interface, which none of the conventional TCs provides.

The half-space Fourier analysis gives a clear insight into the convergence behavior of the proposed TC. A single impedance relation between the tangential traces, as in the Robin TC and the SOTCs, leaves the evanescent interface modes undamped or lets their damping fade back to the Robin behavior beyond the tuned zeros. The proposed two-channel TC, in contrast, has a per-mode convergence factor that decreases monotonically away from cutoff, so that the deeper a mode lies in the evanescent range, the more strongly it is damped, precisely where the conventional TCs stagnate. The double-sweep preconditioner complements this local damping with the global propagation of the interface residual across the whole decomposition.

The numerical experiments confirm this behavior on waveguide discontinuities, an X-band bandpass filter, multilayer printed circuit boards, photonic bandgap structures, and a radome-covered Vivaldi antenna array, with structured and graph-based partitions into up to hundreds of subdomains and problems of up to tens of millions of unknowns. On these challenging large multiscale problems the conventional TCs converge slowly or stagnate, and problems of this kind have increasingly been turned over to direct-solver-based DDMs to avoid these convergence difficulties. The two-channel TC alone reduces the iteration count of the global interface equation by up to an order of magnitude relative to the conventional TCs, and with the preconditioner by up to two orders of magnitude. Beyond the reduced iteration counts, the convergence is robust. In all experiments, the iteration count of the proposed TC grows only weakly with the number of subdomains, and hardly at all with the preconditioner, and it is insensitive to the volume of the subdomains and to the partitioning strategy, whereas the Robin count grows almost linearly with the number of subdomains. In addition to the markedly faster and more robust convergence relative to the conventional TCs, the proposed TC enforces the interface conditions of the decomposed problem more completely, since both the tangential-field and the normal-flux continuity are imposed directly. As a result, the normal-flux jumps across the interfaces fall by three to nine orders of magnitude. This restored continuity contributes to the convergence improvement and keeps the DDM solution accurate at relaxed iterative solver tolerances. Taken together, these effects preserve the accuracy and reduce the solution time significantly.

Several extensions of the method are being pursued. These include nonconformal meshes, on which the tangential edge and normal face traces are coupled across the non-matching interfaces by a cement-type coupling, extensions to low-frequency regimes and multiply connected geometries, and the treatment of non-ideal conductors. A time-domain formulation incorporating nonlinear bulk and lumped elements is also under development, together with a distributed-memory parallel implementation that exploits the independence of the subdomain solves.

\printcredits

\section*{Declaration of competing interest}
The authors declare that they have no known competing financial interests or personal relationships that could have appeared to influence the work reported in this paper.

\section*{Acknowledgments}
This work was supported in part by the Catalyst Award GR-145439 from the Ohio State University President's Research Excellence Program and by the Ohio Supercomputer Center under Grant PAS-0061.

\section*{Data availability}
Data will be made available on request.

\bibliographystyle{model1-num-names}
\bibliography{references}

\end{document}